\documentclass[11pt]{article}
\usepackage[margin=0.92in]{geometry}
\usepackage[T1]{fontenc}
\usepackage[utf8]{inputenc}
\usepackage{lmodern}
\usepackage{amsmath,amssymb}
\usepackage{graphicx}
\usepackage{booktabs}
\usepackage{array}
\usepackage{longtable}
\usepackage{caption}
\usepackage[numbers,sort&compress]{natbib}
\usepackage[hidelinks]{hyperref}
\usepackage{microtype}
\usepackage{xcolor}
\usepackage{enumitem}
\DeclareMathSizes{11}{11}{8}{6.5}
\DeclareMathSizes{10}{10}{7.5}{6.5}
\DeclareMathSizes{9}{9}{7}{6.5}
\DeclareMathSizes{8}{8}{6.5}{6.5}

\title{\textbf{Mediator kinase-module and SAGA core subunits reverse transcriptional control across human T cell states}}
\author{Amir Asiaee\thanks{Department of Biostatistics, Vanderbilt University Medical Center, Nashville, TN 37203, USA. Lead contact and correspondence: \href{mailto:amir.asiaeetaheri@vumc.org}{amir.asiaeetaheri@vumc.org}}\\[0.35em]
\small \textit{Running title:} Coactivator polarity switching in T cells}
\date{}

\begin{document}
\maketitle

\section*{Summary}
\noindent Transcriptional coactivators are modeled as uniform activators, yet deleting \textit{MED12} raises CD25 (\textit{IL2RA}) in resting human $\text{CD4}^+$ T cells while lowering it after stimulation. Across three human $\text{CD4}^+$ T-cell perturbation studies, losing Mediator kinase-module (\textit{MED12}, \textit{CCNC}) or SAGA core subunits raises 72 genes at rest yet lowers them after stimulation. This switch spans 42 opposite-direction genes and five surface receptors, including BTLA and $\mathrm{TCR}\alpha\beta$. Activation matching cut stimulated \textit{IL2RA} loss by 78.0\% while preserving immune-brake contrasts (\textit{PTPN22}, \textit{SLA}, BTLA). \textit{MED12} and SAGA loss converged on H3K27ac enhancer remodeling ($r=0.702$) and a shift from resting (\textit{KLF2}/\textit{FOXO1}) to stimulated (\textit{IRF2}/\textit{CBFB}/\textit{BATF}) transcription factors. CDK8/19 inhibition diverged from \textit{MED12} loss, revealing a non-enzymatic role. Switching genes enriched in IL-2/STAT5 and autoimmune loci, while \textit{MED12} loss cut Th2/Th17 cytokines, raised CXCL9/CXCL10, and gave fourfold apoptosis resistance. Coactivator perturbations must be tested across cell states, distinct from kinase blockade.

\vspace{0.4em}
\noindent\fcolorbox{black!20}{blue!2}{%
\parbox{0.97\textwidth}{%
\small
\textbf{Highlights}
\begin{itemize}[leftmargin=1.4em,itemsep=0.1em,topsep=0.2em]
  \item Mediator kinase and SAGA core/HAT perturbations reverse 114 human T cell genes
  \item \textit{MED12} loss reverses five surface receptors including BTLA and $\mathrm{TCR}\alpha\beta$
  \item Activation matching attenuates \textit{IL2RA} loss while \textit{PTPN22}, \textit{SLA}, and BTLA persist
  \item Switching loci share H3K27ac remodeling, autoimmune risk, and apoptosis resistance
\end{itemize}
\vspace{0.2em}
\textbf{In Brief:} Asiaee shows that Mediator kinase-module and SAGA core/HAT coactivator subunits exert opposite effects on human T cell genes at rest versus after stimulation, linking coactivator polarity switching to H3K27ac enhancer remodeling, state-specific transcription factors, autoimmune risk, and effector survival.
}}
\vspace{0.5em}

\section*{Introduction}

General transcriptional coactivator complexes, including Mediator and SAGA (Spt-Ada-Gcn5 acetyltransferase), bridge sequence-specific transcription factors (TFs) to RNA polymerase II (RNAPII)~\citep{allen2015mediator,soutourina2018mediator,helmlinger2017saga,herbst2021saga}. Both assemblies are organized into distinct functional modules. Mediator binds a dissociable kinase module composed of \textit{MED12}, \textit{MED13}, \textit{CCNC}, and the paralogous kinases \textit{CDK8} and \textit{CDK19}~\citep{fant2019cdk8,luyties2022kinase}. SAGA separates its structural core and histone acetyltransferase (HAT) module from its deubiquitinase (DUB) module, and shares the HAT-associated subunit \textit{SGF29} with the related Ada-Two-A-containing (ATAC) acetyltransferase complex~\citep{helmlinger2017saga,herbst2021saga}. Primary human T cells offer a sharp physiological test of whether these coactivators act as fixed positive amplifiers, because T cells rapidly remodel their transcriptional programs when transitioning from quiescence to activation~\citep{shifrut2018screens,schmidt2022decode,freimer2022networks}. Pooled Perturb-seq screens---which pair CRISPR perturbations with single-cell RNA sequencing~\citep{dixit2016perturbseq,replogle2022genome}---recently uncovered a striking paradox in primary human $\text{CD4}^+$ T cells. Targeted screens for CD25 (the high-affinity interleukin-2 receptor $\alpha$ chain, encoded by \textit{IL2RA}) showed that deleting \textit{MED12} or SAGA subunits raises \textit{IL2RA} in resting cells yet lowers it after stimulation~\citep{arce2025circuits}. A genome-scale CRISPR interference (CRISPRi) Perturb-seq screen likewise found broad state-dependent remodeling and blunted effector maturation after \textit{MED12} knockdown relative to stimulated control cells~\citep{zhu2026gwcd4i}.

Primary human $\text{CD4}^+$ T cells rely on tight state-specific gene control to stay silent toward self-antigens at rest while mounting controlled responses after antigen encounter. Quiescent cells keep paracrine interleukin-2 (\textit{IL2}) transcription low and restrain surface CD25 (\textit{IL2RA}), the inhibitory receptor \textit{LAG3}, and the intracellular phosphatase \textit{PTPN22}, while maintaining basal expression of the costimulatory receptor \textit{CD27}~\citep{hendriks2000cd27,malek2008il2,boyman2012il2,stanford2014ptpn22,andrews2022lag3}. Upon T cell receptor (TCR) engagement, stimulus-responsive enhancers remodel chromatin to drive \textit{IL2RA} induction and effector activation~\citep{simeonov2017enhancers,yang2020chromatin,katko2026multiome}, echoing enhancer priming observed in innate myeloid cells~\citep{alasoo2018priming}. This state-dependent circuitry has direct consequences for human disease and immunotherapy. Autoimmune risk variants near \textit{IL2RA} alter soluble receptor levels and cell-type-specific CD25 expression~\citep{lowe2007il2ra,dendrou2009il2ra}. In human chimeric antigen receptor (CAR) T cells, CRISPR screens for sustained antitumor potency identified \textit{MED12} and \textit{CCNC} as top hits~\citep{freitas2022mediator}. Deleting \textit{MED12} sustained effector function and increased core Mediator (\textit{MED1}) occupancy at STAT-motif enhancers, while Mediator kinase inhibition further boosted \textit{IL2RA}.

Building on the targeted CD25 and genome-scale Perturb-seq screens in primary $\text{CD4}^+$ T cells~\citep{arce2025circuits,zhu2026gwcd4i}, we asked which human genes genuinely switch from repression to activation (or vice versa) between rest and stimulation. We contrasted these switching loci against genes that keep a single regulatory direction (such as \textit{CD27}) or respond only after stimulation (such as \textit{IL2}). Testing sign reversal across conditions in Perturb-seq is vulnerable to two artifacts: fluctuations in shared non-targeting control cells across donors~\citep{squair2021pseudobulk} and off-target silencing by 10-mer promoter seed matches~\citep{hartman2026seed}. To guard against both, we calibrated every expressed gene against matched non-targeting control cells from the same resting and stimulated runs, confirmed subunit selection across held-out donor splits, and required opposite-sign effects in both states via formal directional tests. A second confound is biological: because \textit{MED12} depletion blunts overall T cell activation~\citep{arce2025circuits,zhu2026gwcd4i}, an activation-dependent gene can appear reduced after stimulation simply because perturbed cells are less activated. To separate global activation lag from descriptive associations among equally activated cells, we scored each single cell's activation level using cross-validated classifiers trained on separate cell batches and compared perturbed and control cells at matched activation levels~\citep{kitagawa1955decomp,li2018overlap,schisterman2009overadjustment}.

Finally, to test how Mediator and SAGA produce opposite effects across states---and whether catalytic kinase activity or structural scaffolding drives the switch~\citep{pelish2015mediator,sabari2018condensation}---we integrated three public primary human $\text{CD4}^+$ T cell datasets spanning five Gene Expression Omnibus accessions. First, the genome-scale Zhu CRISPRi Perturb-seq atlas~\citep{zhu2026gwcd4i} profiles resting, 8 h, and 48 h stimulated cells from four donors; from 278,684 genome-wide pseudobulks (donor- and guide-aggregated profiles), we extracted 12,256 pseudobulks covering Mediator, SAGA, five reference transcriptional complexes, and non-targeting controls. Second, the multi-assay Arce study~\citep{arce2025circuits} combines arrayed Cas9 knockout RNA-seq from three donors with multimodal Perturb-CITE-seq~\citep{stoeckius2017citeseq,papalexi2021eccite,frangieh2021perturb}. The Perturb-CITE-seq dataset spans 133,149 quality-controlled single cells from two pooled donors across eight sequencing lanes, 65 guides, and 130 non-isotype surface antibodies (antibody-derived tags, ADTs), enabling simultaneous mRNA and surface-protein readouts. To probe chromatin mechanisms and downstream effector phenotypes, we paired these atlases with Arce H3K27ac CUT\&RUN, ChIP-seq, catalytic CDK8/19 inhibitor profiles (SEL120-34A)~\citep{rzymski2017sel120}, and four-donor cytokine secretome (Luminex) and activation-induced cell death (AICD) assays~\citep{arce2025circuits}. Third, the Yang primary $\text{CD4}^+$ T cell time course~\citep{yang2020chromatin} resolves unperturbed nuclear RNA kinetics from 0 to 24 h to track which transcription factors turn off or on during the switch. Together, this synthesis reveals a genome-wide coactivator polarity switch that links structural Mediator scaffolding and SAGA core chromatin remodeling to autoimmune risk loci and effector T cell survival.

\section*{Results}

\subsection*{Bidirectional sign reversal spans hundreds of human T cell loci and diverges from \textit{CD27} and \textit{IL2} control}

We first asked which Mediator and SAGA subunits switch a gene's regulatory direction between resting and stimulated human $\text{CD4}^+$ T cells, without pre-selecting subunits based on \textit{IL2RA}. Our analysis proceeds in three steps. First, for each depleted subunit we measure how much every expressed gene rises or falls relative to non-targeting controls at rest and again after stimulation. Second, because every perturbation in a run shares the same non-targeting control cells, random noise in those controls can create spurious opposite-sign shifts across states. We therefore benchmark every gene against matched draws of non-targeting control cells ("sham" draws) from the same donors and experimental runs (STAR Methods). Third, a gene counts as a positive-to-negative ($+\to-$) switcher when coactivator knockdown raises its expression at rest yet lowers it after stimulation, and as an opposite negative-to-positive ($-\to+$) switcher when the reverse flip occurs. Across 36 Mediator and SAGA perturbations in the Zhu screen, 20 subunits passed intrinsic quality control (present at 0 h, 8 h, and 48 h with $\ge 2$ clean sgRNAs and no library QC flags). Ten of these 20 met an activity filter chosen without consulting \textit{IL2RA} ($\ge 100$ differentially expressed genes and $>0.10$ transcriptome-wide correlation between independent guides; STAR Methods). These 10 active subunits split cleanly into two groups. Six formed a reversing core: Mediator kinase subunits \textit{MED12} and \textit{CCNC}, SAGA core subunits \textit{TADA1}, \textit{TAF6L}, and \textit{SUPT20H}, and the shared SAGA/ATAC HAT subunit \textit{SGF29}. The remaining four served as non-reversing active controls in Mediator Tail (\textit{MED15}, \textit{MED23}) and SAGA DUB (\textit{USP22}, \textit{ATXN7L3}). We evaluated these panels across 9,853 expressed human genes at 48 h and 9,724 human genes at 8 h (Table~\ref{tab:census}). The lentiviral selection marker \textit{PuroR} (bringing totals to 9,854 and 9,725 features) was tracked separately so transgene artifacts could not enter human gene sets.

\begin{table}[htbp]
\centering
\caption{\textbf{Genome-wide census of coactivator sign reversal across Zhu Perturb-seq panels under joint empirical null calibration.} Values report observed reversing features ($K_{\mathrm{obs}}$), empirical expectation ($E[K_b]$), 99th percentile ($q_{99}$), maximum across $B=10{,}000$ joint non-targeting sham draws, and one-sided empirical $P$-values across expressed features ($n=9{,}853$ human genes plus \textit{PuroR}, 9,854 total at 48 h; $n=9{,}724$ human genes, 9,725 total at 8 h; DM, donor-matched; $z_{\mathrm{R}}$ and $z_{\mathrm{S}}$, sham-standardized resting and stimulated $z$-scores; $z_\Delta$, stimulated-minus-resting shift $z$-score; Six-subunit core: \textit{MED12}, \textit{CCNC}, \textit{TADA1}, \textit{TAF6L}, \textit{SUPT20H}, \textit{SGF29}; Seven-subunit panel adds \textit{CDK8}). \textit{PuroR} is absent from all strict (72, 42) and Dual-BH (151, 114) human gene sets.}
\label{tab:census}
\footnotesize
\setlength{\tabcolsep}{4.0pt}
\begin{tabular}{@{}lllrrrrl@{}}
\toprule
Panel & Time Arm & Criterion (Direction) & $K_{\mathrm{obs}}$ & $E[K_b]$ & $q_{99}$ & Sham Max & $P_{\mathrm{emp}}$ \\
\midrule
Six-subunit core & 48 h & Strict unanimous DM ($+\to-$) & 72 & 1.84 & 7.0 & 21 & $1.0\times 10^{-4}$ \\
Six-subunit core & 48 h & Strict unanimous DM ($-\to+$) & 42 & 2.48 & 8.0 & 24 & $1.0\times 10^{-4}$ \\
Six-subunit core & 48 h & Calibrated $z_{\mathrm{R}}>2, z_{\mathrm{S}}<-2$ ($+\to-$) & 204 & 4.09 & 25.0 & 78 & $1.0\times 10^{-4}$ \\
Six-subunit core & 48 h & Calibrated $z_{\mathrm{R}}<-2, z_{\mathrm{S}}>2$ ($-\to+$) & 173 & 4.08 & 24.0 & 90 & $1.0\times 10^{-4}$ \\
Six-subunit core & 48 h & Dual-BH $\mathrm{FDR}<0.05$ ($+\to-$) & 151 & --- & --- & --- & --- \\
Six-subunit core & 48 h & Dual-BH $\mathrm{FDR}<0.05$ ($-\to+$) & 114 & --- & --- & --- & --- \\
Six-subunit core & 48 h & State-amp.\ ($z_{\mathrm{R}},z_{\mathrm{S}}<-2, z_\Delta<-3$) & 62 & 0.014 & 1.0 & 5 & $1.0\times 10^{-4}$ \\
Six-subunit core & 8 h & Strict unanimous DM ($+\to-$) & 16 & 1.90 & 7.0 & 25 & $2.0\times 10^{-4}$ \\
Six-subunit core & 8 h & Calibrated $z_{\mathrm{R}}>2, z_{\mathrm{S}}<-2$ ($+\to-$) & 84 & 3.80 & 22.0 & 67 & $1.0\times 10^{-4}$ \\
Six-subunit core & 8 h & Calibrated $z_{\mathrm{R}}<-2, z_{\mathrm{S}}>2$ ($-\to+$) & 93 & 4.71 & 27.0 & 69 & $1.0\times 10^{-4}$ \\
Seven-subunit panel & 48 h & Strict pooled (25-gene, $+\to-$) & 25 & 0.56 & 3.0 & 10 & $1.0\times 10^{-4}$ \\
Seven-subunit panel & 48 h & Strict DM ($+\to-$) & 24 & 0.45 & 3.0 & 7 & $1.0\times 10^{-4}$ \\
Seven-subunit panel & 48 h & Strict DM ($-\to+$) & 12 & 0.65 & 3.0 & 15 & $2.0\times 10^{-4}$ \\
\bottomrule
\end{tabular}
\end{table}

\begin{figure}[htbp]
\centering
\includegraphics[width=\textwidth]{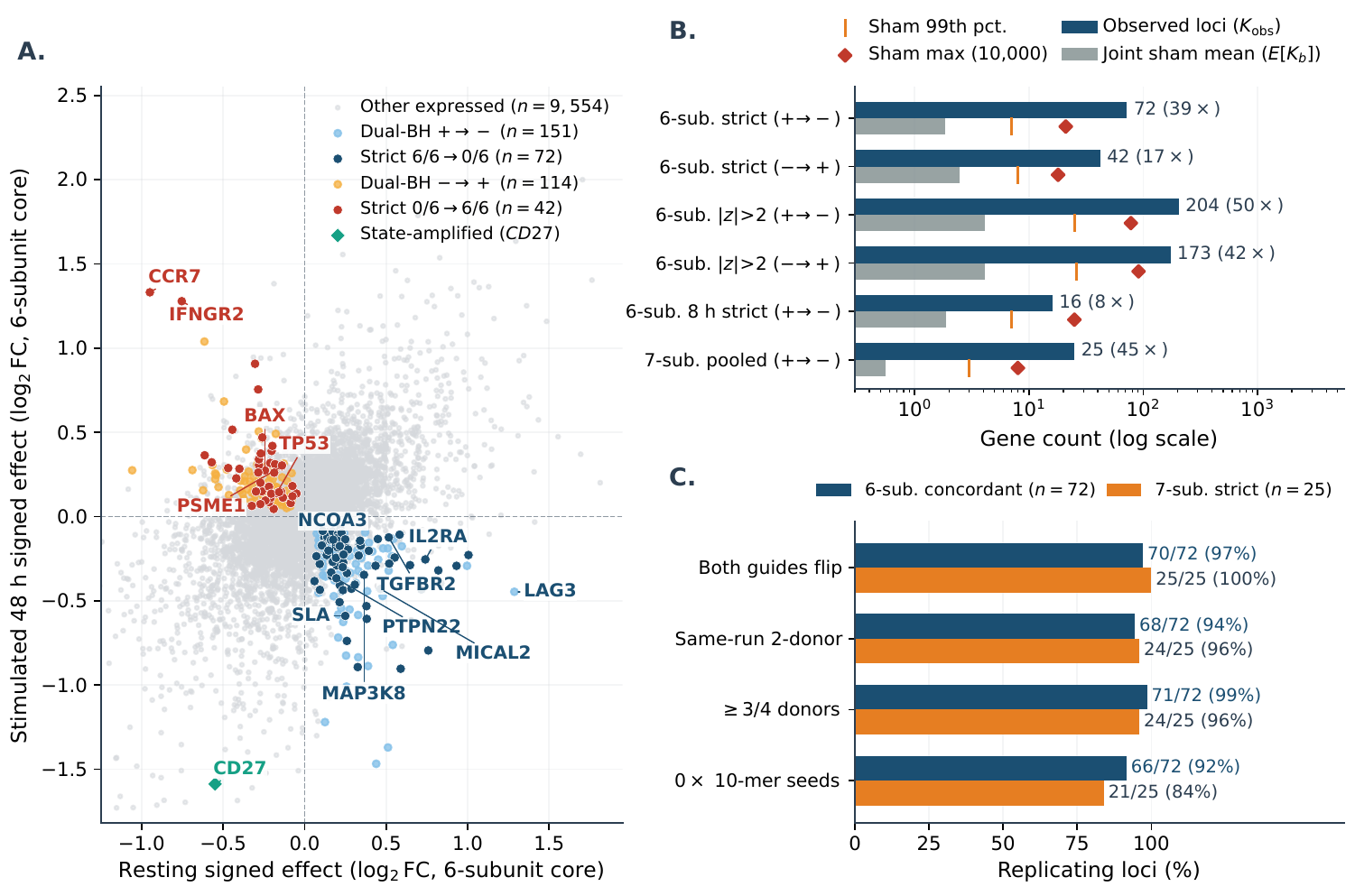}
\caption{\textbf{Joint empirical null calibration identifies a bidirectional coactivator reversal program distinct from state-amplified \textit{CD27} in primary human $\text{CD4}^+$ T cells.} \textbf{A.} Genome-wide resting versus 48 h stimulated signed mean perturbation effects ($\log_2\mathrm{FC}$) across the six-subunit reversing core (\textit{MED12}, \textit{CCNC}, \textit{TADA1}, \textit{TAF6L}, \textit{SUPT20H}, \textit{SGF29}; $n=9{,}853$ expressed human genes plus \textit{PuroR}, 9,854 total in Zhu Perturb-seq). Colored points distinguish the 72 stringently concordant $+\to-$ targets and the 42 reciprocal negative-to-positive ($-\to+$) switchers, non-strict dual-marginal Benjamini--Hochberg targets from the total $\mathrm{FDR}<0.05$ screen intersections (Dual-BH total $n=151$ $+\to-$; $n=114$ $-\to+$), and unidirectional state-amplified reference \textit{CD27}. \textbf{B.} Observed reversing feature counts ($K_{\mathrm{obs}}$, navy) compared against matched non-targeting control draws ($E[K_b]$, gray bars; 99th percentile, orange markers; sham maximum over $B=10{,}000$ draws, red diamonds) across strict, calibrated $|z|>2$, early 8 h onset, and seven-subunit consensus tiers. \textbf{C.} Technical checks evaluating concordance of panel means across independent guide positions, replication in the two donors processed in matched runs, consistency in $\ge 3$ of 4 donors, and screening against off-target 3$^\prime$ 10-mer promoter seed matches~\citep{hartman2026seed} across the 72 stringently concordant targets ($n=72$) and the 25-gene strict panel ($n=25$).}
\label{fig:landscape}
\end{figure}

Depleting every subunit in the six-subunit core raised expression at rest and lowered it at 48 h for 72 consistently reversing human genes, compared with only $1.84$ expected false positives under sham draws ($E[K_b]=1.84$; Fig.~\ref{fig:landscape}A,B; Table~\ref{tab:census}). These 72 targets included \textit{IL2RA}, \textit{PTPN22}, \textit{SLA}, \textit{TGFBR2}, \textit{MAP3K8}, \textit{MICAL2}, and \textit{NCOA3}. To confirm that switching did not depend on one threshold, we applied three complementary statistical tiers. First, sham-calibrated $z$-score thresholding identified 204 $+\to-$ human genes ($49.9$-fold above sham). Second, intersecting separate Benjamini--Hochberg false-discovery screens at rest and 48 h (Dual-BH, $\mathrm{FDR}<0.05$ in each state)~\citep{benjamini1995fdr} yielded 151 loci including \textit{LAG3}~\citep{andrews2022lag3}. Third, a stricter composite-null intersection--union test (IUT)---which directly rules out every non-reversing outcome---retained 60 $+\to-$ genes at directional $\mathrm{FDR}<0.05$ (34 overlapping the 72 consistently reversing targets) and 24 opposite $-\to+$ genes (13 overlapping the 42 strict $-\to+$ switchers below; Supplemental Tables~S1 and S6). Effect sizes were also robust. Requiring a mean shift of at least $0.05$ $\log_2\mathrm{FC}$ across the six subunits ($|\hat{\beta}_{\mathrm{panel}}|\ge 0.05$) in both states kept 100\% (72 of 72) of $+\to-$ and 95\% (40 of 42) of $-\to+$ strict loci. Requiring every individual subunit to exceed $0.02$ $\log_2\mathrm{FC}$ still preserved 53 of 72 and 26 of 42 loci. Adding \textit{CDK8}, which is buffered by its paralog \textit{CDK19}, shrank the unanimous consensus to a 25-gene strict panel across pooled donors (24 when donor-matched; Table~\ref{tab:census}). Excluding \textit{CDK8} thus recovered a threefold larger core (73 pooled, 72 donor-matched). Tracking 0 h, 8 h, and 48 h kinetics also separated rapid from delayed switchers. At 8 h, \textit{IL2RA} and \textit{LAG3} moved near zero and \textit{PTPN22} stayed elevated before inverting by 48 h. By contrast, 16 early switchers led by \textit{SLA} already inverted by 8 h, with 4 also meeting 48 h strict rules (Fig.~\ref{fig:landscape}B; Supplemental Fig.~S1A).

A second group of 42 human genes switched in the opposite direction ($-\to+$): depleting any core subunit lowered their expression at rest yet raised it at 48 h (Fig.~\ref{fig:landscape}A,B; Table~\ref{tab:census}; Supplemental Table~S1). Under broader thresholds, calibrated $z$-scores identified 173 $-\to+$ genes ($42.4$-fold above sham; \textit{PuroR} excluded) and Dual-BH identified 114 loci, capturing $60\%$ (25 of 42) and $57\%$ (24 of 42) of the 42 strict targets, respectively. Prominent $-\to+$ targets included the homing receptor \textit{CCR7}, interferon receptor \textit{IFNGR2}, immunoproteasome subunits \textit{PSME1} and \textit{PSMB8}, and pro-apoptotic genes \textit{TP53}, \textit{BAX}, and \textit{TRIM22} (Supplemental Table~S6). Separating these bidirectional switchers from unidirectional T cell genes revealed two distinct non-switching regimes. First, 62 state-amplified loci showed deeper repression after stimulation while keeping the same negative sign, led by costimulatory \textit{CD27} ($-0.550$ $\log_2\mathrm{FC}$ at rest to $-1.587$ at 48 h vs.\ controls). Second, paracrine \textit{IL2} stayed nearly silent at rest in control cells ($8.1$ counts per million [CPM] at rest vs.\ $843.8$ CPM at 8 h). Its stimulated-minus-resting perturbation shift stayed within sham noise (shift $z$-score $z_\Delta=-0.61$), contrasting resting cytokine silence with inverse \textit{IL2RA} control.

Next, we verified that sign reversal was not driven by single donors, single sgRNAs, batch runs, or off-target promoter silencing (Fig.~\ref{fig:landscape}C; Supplemental Fig.~S1B; Supplemental Tables~S1, S5, and S6). Across all six balanced 2-versus-2 splits of the four Zhu donors, genome-wide stimulated-minus-resting perturbation shifts in discovery donors correlated tightly with the remaining unseen donors ($r=0.633\text{--}0.705$), recovering 26--58 strict $+\to-$ and 11--85 strict $-\to+$ genes in those unseen donors. Both independent sgRNAs per subunit flipped polarity in $97\%$ (70 of 72) of concordant targets and $100\%$ (25 of 25) of the 25-gene strict panel. At 48 h, \textit{MED12} totaled 186 cells passing quality control (22 for guide 1 and 164 for guide 2); guide 1 fell below Zhu's per-guide differential-expression threshold, leaving guide 2 to represent 48 h \textit{MED12} in guide position 1 (Supplemental Table~S5). Reversal held in at least three of four donors for $99\%$ (71 of 72) of concordant targets and $96\%$ (24 of 25) of the 25-gene strict panel, including $72\%$ (18 of 25) in all four donors. It likewise held across the two donors processed in matched experimental runs for $94\%$ (68 of 72) and $96\%$ (24 of 25) of targets, with $82\%$ (59 of 72) and $76\%$ (19 of 25) replicating in both donors individually. Finally, we screened for CRISPRi off-target effects caused by 3$^\prime$ 10-mer seed matches inside target promoters ($\pm 1\,$kb around transcription start sites) or neighboring-gene repression~\citep{hartman2026seed}. Across the nine screened Mediator and SAGA perturbations (the six core subunits plus \textit{CDK8}, \textit{USP22}, and \textit{ATXN7L3}), $92\%$ (66 of 72) of concordant targets and $84\%$ (21 of 25) of the 25-gene strict panel had zero promoter seed matches. Restricting to the six-subunit core yielded $94\%$ (68 of 72) and $88\%$ (22 of 25) seed-free targets. Bidirectional polarity switching is therefore a broad, reproducible feature of human $\text{CD4}^+$ T cells that spares constitutive costimulators like \textit{CD27} and activation-restricted cytokines like \textit{IL2}.

\subsection*{Sign reversal localizes to structural Mediator kinase and SAGA core/HAT modules rather than paralog-buffered kinases}

\begin{figure}[htbp]
\centering
\includegraphics[width=\textwidth]{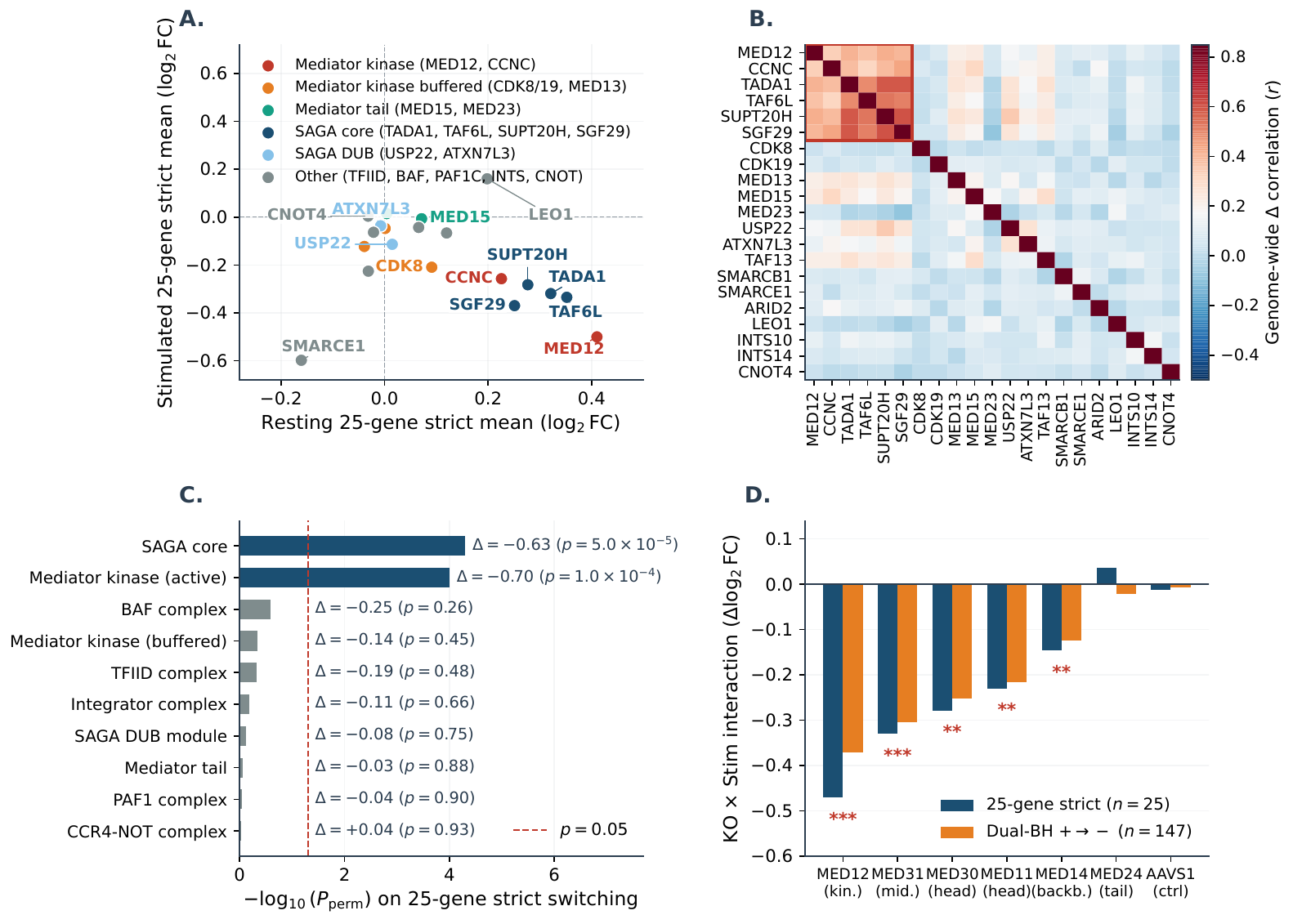}
\caption{\textbf{Context-gated polarity switching localizes selectively to structural Mediator kinase and SAGA core/HAT coactivator modules.} \textbf{A.} Resting versus 48 h stimulated mean effects across the 25-gene strict panel for all 21 subunits passing minimum cell coverage across seven transcriptional complexes in Zhu Perturb-seq. Structural Mediator kinase (\textit{MED12}, \textit{CCNC}) and SAGA core/HAT-module (\textit{TADA1}, \textit{TAF6L}, \textit{SUPT20H}, shared SAGA/ATAC \textit{SGF29}) subunits form the high-amplitude $+\to-$ cluster. \textbf{B.} Pairwise Pearson correlation matrix of genome-wide context shift vectors ($\Delta\log_2\mathrm{FC}$, $n=9{,}854$ features), showing cohesion within the six-subunit reversing core (red outline, mean $r=0.454$) relative to paralog-buffered kinase subunits, SAGA DUB, Mediator Tail, TFIID, BAF, PAF1C, Integrator, and CCR4-NOT. \textbf{C.} Permutation tests shuffling resting and stimulated labels within each donor ($B=20{,}000$) on mean 25-gene strict switching ($|\Delta|$), isolating specificity to the active Mediator kinase (\textit{MED12}--\textit{CCNC}) and SAGA core/HAT modules against eight non-switching assemblies (red dashed line, $P=0.05$). \textbf{D.} Monotonic architectural gradient of negative $\mathrm{KO}\times\mathrm{Stimulation}$ interaction magnitude ($|\Delta|$) across arrayed Cas9 Mediator knockouts in the Arce knockout Teff cohort (\textit{MED12} $>$ \textit{MED31} $>$ \textit{MED30} $>$ \textit{MED11} $>$ \textit{MED14} $\gg$ \textit{MED24} $\approx$ AAVS1) over the 25-gene strict panel and Dual-BH $+\!\to\!-$ targets ($^{*}$ $P<0.05$, $^{**}$ $P<0.01$, $^{***}$ $P<0.001$).}
\label{fig:architecture}
\end{figure}

We next asked whether polarity switching is shared across general transcriptional complexes or restricted to specific modules of Mediator and SAGA. In the Zhu Perturb-seq screen, we compared 10 subcomplex modules spanning all 21 subunits passing coverage thresholds across seven transcriptional complexes (Fig.~\ref{fig:architecture}A). Bidirectional switching concentrated tightly inside Mediator kinase (\textit{MED12}--\textit{CCNC}) and SAGA core/HAT (\textit{TADA1}, \textit{TAF6L}, \textit{SUPT20H}, and shared SAGA/ATAC \textit{SGF29}), rather than TFIID, BAF, PAF1C, Integrator, or CCR4-NOT~\citep{soutourina2018mediator,helmlinger2017saga,herbst2021saga}. By contrast, Mediator kinase-module subunits buffered by paralogs (\textit{CDK8}, \textit{CDK19}, \textit{MED13}) produced weak shifts~\citep{fant2019cdk8,luyties2022kinase,freitas2022mediator}, and the remaining assemblies showed no module-wide switching across the 25-gene strict panel relative to chance.

Correlating genome-wide stimulated-minus-resting shift profiles ($\Delta\log_2\mathrm{FC}$) across all 9,854 expressed features confirmed this modular split (Fig.~\ref{fig:architecture}B; Supplemental Table~S7). Subunits inside the six-subunit reversing core correlated at $r=0.454$, over twice their correlation with SAGA DUB ($r=0.206$) and fourfold above Mediator Tail ($r=0.112$). To test statistical specificity, we randomly swapped resting and stimulated labels within each donor ($B=20{,}000$ permutations; STAR Methods) and evaluated the mean stimulated-minus-resting shift ($\Delta$) across the 25-gene strict $+\to-$ panel (Fig.~\ref{fig:architecture}C). Only active Mediator kinase (\textit{MED12}--\textit{CCNC}; $\Delta=-0.697$) and SAGA core/HAT ($\Delta=-0.627$) exceeded the $P=0.05$ permutation threshold, whereas all eight other assemblies matched chance expectation (Supplemental Table~S7).

To test how switching maps onto Mediator's physical architecture, we examined an arrayed Cas9 knockout series in conventional effector $\text{CD4}^+$ T cells (Teff; three donors, resting and 48 h restimulated) from the Arce study~\citep{arce2025circuits}, using safe-harbor AAVS1 edits as neutral controls (Fig.~\ref{fig:architecture}D; Table~\ref{tab:replication}). Deleting \textit{MED12} produced the steepest stimulated-minus-resting drop relative to AAVS1 ($\Delta_{\mathrm{25}}=-0.471$ on the 25-gene strict panel; $\Delta_{\mathrm{72}}=-0.418$ on the 72 concordant targets). Moving away from the kinase module across Mediator's Middle (\textit{MED31}), Head (\textit{MED30}, \textit{MED11}), and central backbone (\textit{MED14}) domains progressively weakened the shift, until distal Tail \textit{MED24} matched AAVS1 controls (Table~\ref{tab:replication}; Supplemental Tables~S2 and S7). Direct within-donor comparisons ($\Delta\Delta$, the difference in $\Delta$ between two knockouts) confirmed that \textit{MED12} exceeded distal Tail \textit{MED24} ($\Delta\Delta=-0.484$ on the 25-gene strict panel; $-0.332$ on the 72 concordant targets), Head \textit{MED11} ($-0.211$), and backbone \textit{MED14} ($-0.299$). In cryo-EM structures of the eukaryotic CDK8 kinase module (CKM)---resolved in yeast and reviewed across species~\citep{luyties2022kinase}---\textit{MED12} and \textit{MED13} anchor the module directly to core Mediator while \textit{CDK8} and \textit{CCNC} sit distally. This structural gradient therefore points to physical coupling between the kinase module and core Mediator rather than catalytic kinase activity or distal Tail binding.

\subsection*{Cas9 knockouts and single-cell Perturb-CITE-seq replicate mRNA and surface receptor polarity switching}

\begin{figure}[htbp]
\centering
\includegraphics[width=\textwidth]{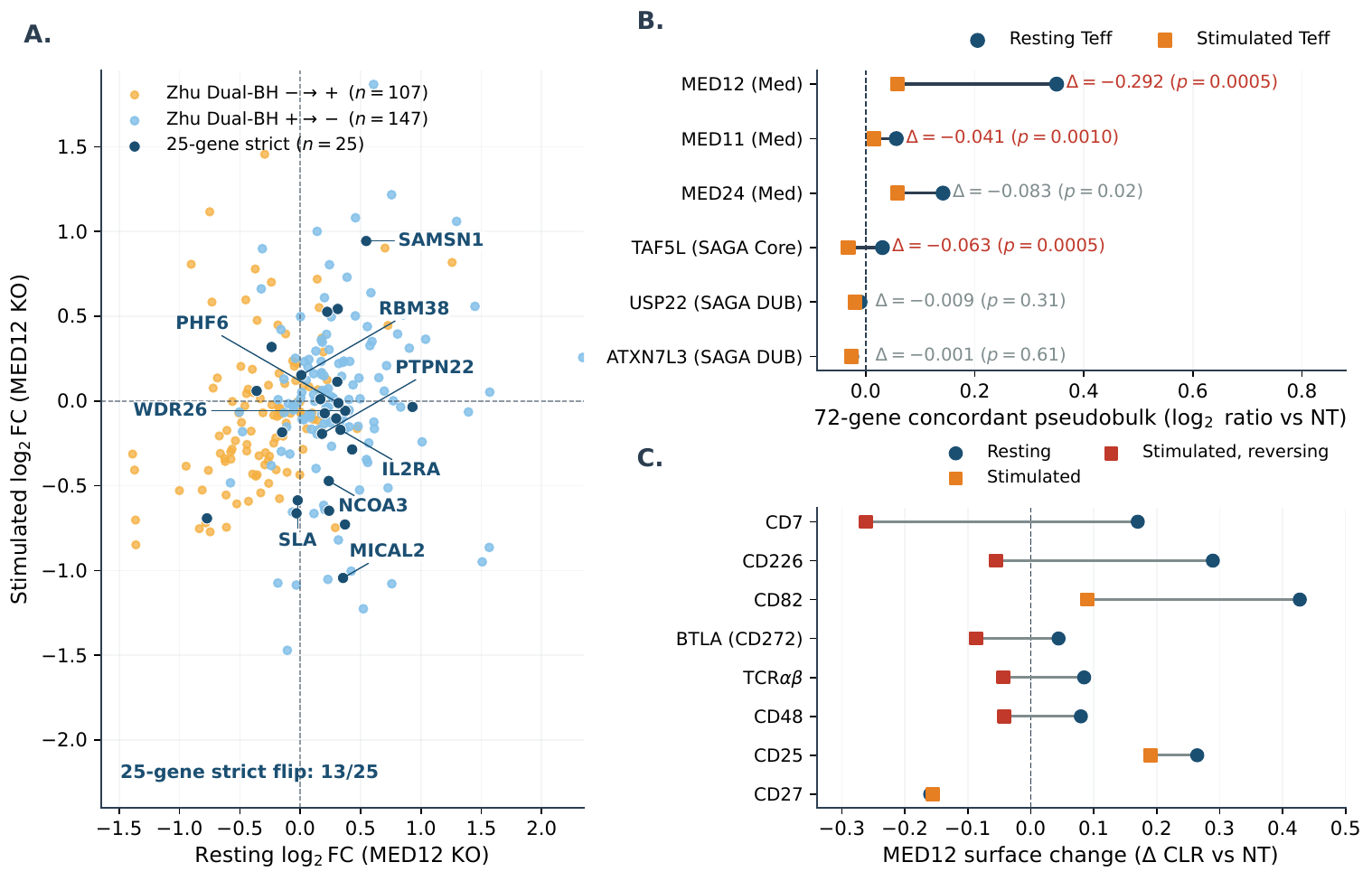}
\caption{\textbf{Arrayed Cas9 knockout and single-cell Perturb-CITE-seq replicate transcriptional and surface protein sign reversal.} \textbf{A.} Resting versus stimulated $\log_2\mathrm{FC}$ in Arce Cas9 KO Teff after \textit{MED12} deletion across expressed Dual-BH $+\to-$ ($n=147$), expressed Dual-BH $-\to+$ ($n=106$), and 25-gene strict panel ($n=25$, $52\%$ [13/25] flipping sign) candidates. \textbf{B.} Multimodal Arce Perturb-CITE-seq Teff shifts across the 72 stringently concordant targets comparing resting (navy circles) versus 48 h restimulated (orange squares) lane-pseudobulk $\log_2$ ratios versus Non-Targeting, showing negative shifts for \textit{MED12} ($P_{\mathrm{matched}}=5.0\times 10^{-4}$), \textit{MED11} ($P_{\mathrm{matched}}=0.0010$), and orthogonal SAGA core \textit{TAF5L} ($P_{\mathrm{matched}}=5.0\times 10^{-4}$), weaker attenuation for \textit{MED24} ($P_{\mathrm{matched}}=0.0165$), and null shifts for SAGA DUB \textit{USP22} and \textit{ATXN7L3}. \textbf{C.} Surface antibody centered log-ratio reprogramming ($\Delta\mathrm{CLR}$ vs.\ Non-Targeting) upon \textit{MED12} CRISPRi in Perturb-CITE-seq Teff, comparing direct surface sign reversal across CD7, CD226, BTLA/CD272, $\mathrm{TCR}\alpha\beta$, and CD48 alongside CD82 and CD25, which attenuated downward without crossing zero, and comparably negative CD27 ($-0.160\to -0.155$).}
\label{fig:replication}
\end{figure}

We next asked whether coactivator switching reproduces under complete Cas9 gene deletion and extends from mRNA to cell-surface proteins in single human T cells. To test this without re-selecting genes, we tested our fixed discovery gene sets in two independent Arce datasets (Table~\ref{tab:replication}; Supplemental Tables~S2 and S7). The first was arrayed Cas9 knockouts in Teff cells across three donors (resting and 48 h restimulated vs.\ AAVS1). The second was Zim3-dCas9 Perturb-CITE-seq in 133,149 singlets from two pooled donors across eight lanes versus non-targeting guides, measuring mRNA alongside 130 surface proteins via antibody-derived tags (ADTs). For each gene set, we tracked both set-level negative state shifts ($\Delta$, which capture attenuation after stimulation) and outright sign flips across zero (individual genes switching from positive at rest to negative after stimulation). In Arce Cas9-knockout Teff cells, \textit{MED12} deletion produced strong negative shifts across the 25-gene strict panel ($\Delta=-0.471$), the 72 concordant targets ($\Delta=-0.418$), and Dual-BH $+\to-$ loci ($\Delta=-0.370$). Individual genes flipped sign outright in $52\%$ (13 of 25), $39\%$ (27 of 70 expressed in this cohort), and $41\%$ (60 of 147 expressed) of targets across those sets (Fig.~\ref{fig:replication}A). Core switchers including \textit{IL2RA}, \textit{PTPN22}, \textit{MICAL2}, \textit{NCOA3}, \textit{MAP3K8}, \textit{LAG3}, and \textit{SLA} all replicated strong negative interactions, whereas \textit{IL2} fell strictly after stimulation (Supplemental Table~S7).

\begin{table}[htbp]
\centering
\caption{\textbf{Multi-cohort replication across arrayed Cas9 knockouts and multimodal Perturb-CITE-seq.} Rest, Stim, and Shift ($\Delta$) report edgeR $\log_2\mathrm{FC}$ vs.\ AAVS1 in Arce Cas9 KO (three donors) and lane-pseudobulk $\log_2$ ratios vs.\ Non-Targeting in Arce Perturb-CITE-seq (two pooled donors, eight lanes). Matched-gene permutation $P$-values ($B=5{,}000$ in Cas9 KO, $B=2{,}000$ in Perturb-CITE-seq) test directional negative $\mathrm{Stim}-\mathrm{Rest}$ shifts ($\Delta$) across the 25-gene strict panel, the 72 stringently concordant targets ($n=70$ in Cas9 KO; $n=69$ Teff, $n=67$ Treg in Perturb-CITE-seq), and expressed Dual-BH $+\to-$ gene sets ($n=147$ Teff, $n=146$ Treg in Cas9 KO; $n=143$ Teff, $n=145$ Treg in Perturb-CITE-seq).}
\label{tab:replication}
\footnotesize
\setlength{\tabcolsep}{3.5pt}
\begin{tabular}{@{}lllrrrrl@{}}
\toprule
Cohort & Cell & Perturbation & Gene Set & Rest & Stim & Shift ($\Delta$) & $P_{\mathrm{matched}}$ \\
\midrule
Arce Cas9 KO & Teff & \textit{MED12} (Kinase) & 25-gene strict & $+0.212$ & $-0.259$ & $-0.471$ & $0.0048$ \\
Arce Cas9 KO & Teff & \textit{MED12} (Kinase) & 72 concordant & $+0.323$ & $-0.095$ & $-0.418$ & $2.0\times 10^{-4}$ \\
Arce Cas9 KO & Teff & \textit{MED12} (Kinase) & Dual-BH $+\!\to\!-$ & $+0.331$ & $-0.039$ & $-0.370$ & $2.0\times 10^{-4}$ \\
Arce Cas9 KO & Teff & \textit{MED31} (Middle) & Dual-BH $+\!\to\!-$ & $+0.081$ & $-0.224$ & $-0.304$ & $2.0\times 10^{-4}$ \\
Arce Cas9 KO & Teff & \textit{MED30} (Head) & Dual-BH $+\!\to\!-$ & $+0.118$ & $-0.133$ & $-0.252$ & $0.0028$ \\
Arce Cas9 KO & Teff & \textit{MED11} (Head) & Dual-BH $+\!\to\!-$ & $+0.119$ & $-0.098$ & $-0.217$ & $0.0030$ \\
Arce Cas9 KO & Teff & \textit{MED14} (Backbone) & Dual-BH $+\!\to\!-$ & $+0.117$ & $-0.006$ & $-0.124$ & $0.0076$ \\
Arce Cas9 KO & Teff & \textit{MED24} (Tail) & Dual-BH $+\!\to\!-$ & $+0.047$ & $+0.026$ & $-0.021$ & $0.4375$ \\
Arce Cas9 KO & Teff & AAVS1 (Control) & Dual-BH $+\!\to\!-$ & $+0.024$ & $+0.017$ & $-0.007$ & $0.6035$ \\
Arce Cas9 KO & Treg & \textit{MED12} (Kinase) & Dual-BH $+\!\to\!-$ & $+0.355$ & $+0.147$ & $-0.208$ & $2.0\times 10^{-4}$ \\
Arce Perturb-CITE-seq & Teff & \textit{MED12} (Kinase) & 25-gene strict & $+0.294$ & $-0.033$ & $-0.327$ & $5.0\times 10^{-4}$ \\
Arce Perturb-CITE-seq & Teff & \textit{MED12} (Kinase) & 72 concordant & $+0.350$ & $+0.058$ & $-0.292$ & $5.0\times 10^{-4}$ \\
Arce Perturb-CITE-seq & Teff & \textit{MED12} (Kinase) & Dual-BH $+\!\to\!-$ & $+0.309$ & $+0.012$ & $-0.297$ & $5.0\times 10^{-4}$ \\
Arce Perturb-CITE-seq & Teff & \textit{MED11} (Head) & 25-gene strict & $+0.051$ & $-0.022$ & $-0.073$ & $0.0110$ \\
Arce Perturb-CITE-seq & Teff & \textit{MED11} (Head) & 72 concordant & $+0.056$ & $+0.015$ & $-0.041$ & $0.0010$ \\
Arce Perturb-CITE-seq & Teff & \textit{MED24} (Tail) & 72 concordant & $+0.142$ & $+0.058$ & $-0.083$ & $0.0165$ \\
Arce Perturb-CITE-seq & Teff & \textit{TAF5L} (SAGA Core) & 25-gene strict & $+0.015$ & $-0.043$ & $-0.058$ & $0.0290$ \\
Arce Perturb-CITE-seq & Teff & \textit{TAF5L} (SAGA Core) & 72 concordant & $+0.031$ & $-0.032$ & $-0.063$ & $5.0\times 10^{-4}$ \\
Arce Perturb-CITE-seq & Teff & \textit{USP22} (SAGA DUB) & 25-gene strict & $-0.024$ & $-0.047$ & $-0.024$ & $0.3848$ \\
Arce Perturb-CITE-seq & Teff & \textit{ATXN7L3} (SAGA DUB) & 25-gene strict & $-0.008$ & $-0.046$ & $-0.038$ & $0.1029$ \\
Arce Perturb-CITE-seq & Treg & \textit{MED12} (Kinase) & Dual-BH $+\!\to\!-$ & $+0.229$ & $-0.016$ & $-0.245$ & $5.0\times 10^{-4}$ \\
\bottomrule
\end{tabular}
\end{table}

Partial CRISPRi knockdown in Arce Perturb-CITE-seq replicated both Mediator kinase and orthogonal SAGA core switching in single Teff cells (Fig.~\ref{fig:replication}B; Table~\ref{tab:replication}). Under \textit{MED12} knockdown, mean expression across the 25-gene strict panel crossed zero ($\Delta=-0.327$), and \textit{MED12} again exceeded distal Tail \textit{MED24} on single-cell $\log_2(\text{counts per 10,000 [CP10K]}+1)$ shifts ($\Delta\Delta=-0.102$). Across the broader 72 concordant targets ($35\%$ [24 of 69 expressed] individual-gene flips) and Dual-BH sets, resting elevation dropped sharply toward zero after restimulation without crossing below control. Individually, lane-weighted comparisons against non-targeting controls flipped sign outright for \textit{IL2RA} ($+0.205 \to -0.121$) and \textit{PTPN22} ($+0.106 \to -0.057$). SAGA core subunit \textit{TAF5L} lacked sufficient coverage in the Zhu screen, but provided an independent SAGA test here. In Perturb-CITE-seq, \textit{TAF5L} reproduced negative set-level switching across both the 25-gene strict panel and the 72 concordant targets ($33\%$ [23 of 69 expressed] individual flips) at smaller amplitude than \textit{MED12}. By contrast, SAGA DUB controls \textit{USP22} and \textit{ATXN7L3} remained null (Table~\ref{tab:replication}; Supplemental Table~S7).

We next tested whether regulatory T cells (Treg, marked by \textit{FOXP3}), which constitutively express high surface CD25 to maintain immune tolerance, buffer this coactivator switch. Formal three-way $\mathrm{Perturbation}\times\mathrm{Stimulation}\times\mathrm{Lineage}$ interaction tests ($\Delta\Delta = \Delta_{\mathrm{Teff}} - \Delta_{\mathrm{Treg}}$) showed that Treg cells indeed buffered stimulated \textit{MED12}-knockout collapse in complete Cas9 knockouts ($\Delta\Delta=-0.289$ on the 72 concordant targets; $-0.254$ on the 25-gene strict panel). Across Dual-BH $+\to-$ genes, Cas9 \textit{MED12} deletion shifted Treg less steeply than Teff ($\Delta=-0.208$ vs.\ $-0.370$). In Perturb-CITE-seq, Treg cells likewise eliminated \textit{TAF5L} collapse and showed a smaller \textit{MED12} shift on the 25-gene strict panel ($\Delta\Delta=-0.040$), even though their Dual-BH stimulated mean sat slightly below control ($-0.016$ vs.\ $+0.012$ in Teff; Supplemental Fig.~S2A,B; Supplemental Table~S7).

We next asked whether mRNA polarity switching propagates to cell-surface receptor abundance, where slower protein turnover can lag partial knockdown. Indeed, under partial \textit{MED12} CRISPRi in Perturb-CITE-seq Teff~\citep{arce2025circuits}, surface CD25 protein stayed elevated relative to control after 48 h restimulation ($+0.264 \to +0.190$ centered log-ratio [$\Delta\mathrm{CLR}$], a standard per-cell antibody normalization) even as \textit{IL2RA} mRNA dropped below control (Fig.~\ref{fig:replication}C; Supplemental Fig.~S3A,B). By contrast, complete Cas9 deletion in the published Arce flow cytometry time course~\citep{arce2025circuits} drove CD25 protein median fluorescence intensity (MFI) below AAVS1 control at 24--48 h ($0.77\times\text{--}0.79\times$ versus $2.09\times$ at 0 h). Scanning all 130 non-isotype surface antibodies in Perturb-CITE-seq (excluding 7 isotype controls from the 137-antibody panel) under both CLR~\citep{stoeckius2017citeseq} and isotype-referenced $\log_2$ background scaling~\citep{mule2022dsb} identified five receptors that inverted polarity ($+\to-$) under both normalizations: CD7, CD226, BTLA/CD272, $\mathrm{TCR}\alpha\beta$, and CD48. CD11a inverted only under CLR scaling, whereas surface CD27 stayed consistently negative in both states ($-0.160 \to -0.155$ $\Delta\mathrm{CLR}$; Supplemental Table~S7). Coactivator switching therefore replicates across complete knockouts and partial knockdowns and reaches multiple T cell surface receptors including BTLA and $\mathrm{TCR}\alpha\beta$.

\subsection*{Conditioning on post-perturbation activation state separates \textit{IL2RA} attenuation from persistent within-state associations}

\begin{figure}[htbp]
\centering
\includegraphics[width=\textwidth]{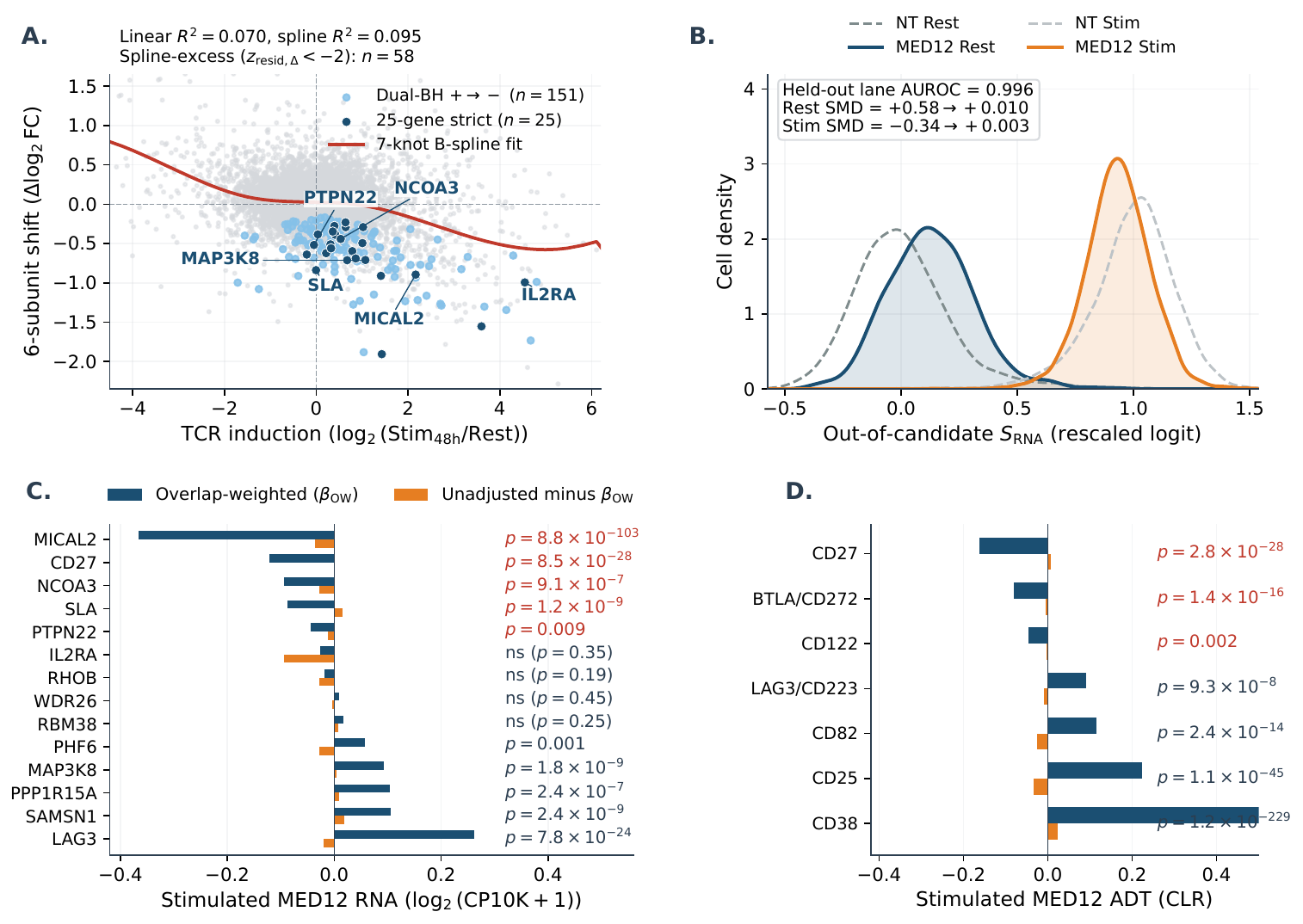}
\caption{\textbf{Overlap weighting on out-of-fold activation scores separates \textit{IL2RA} attenuation from persistent within-state contrasts.} \textbf{A.} Relationship between physiological TCR induction ($\log_2(\mathrm{Stim}_{48\mathrm{h}}/\mathrm{Rest})$) and six-subunit switching shift ($\Delta\log_2\mathrm{FC}$) in Zhu Perturb-seq, showing a smooth nonlinear fit (red; linear $R^2=0.070$, nonlinear $R^2=0.095$) and $n=58$ Dual-BH $+\to-$ loci exceeding the smooth induction curve ($z_{\mathrm{resid},\Delta}<-2$). \textbf{B.} Unweighted density of the out-of-fold RNA activation score ($S_{\mathrm{RNA}}$, nested cross-validation area under the ROC curve $\mathrm{AUROC}=0.9959$) across Perturb-CITE-seq Teff cells under \textit{MED12} CRISPRi versus Non-Targeting guides, showing resting elevation (standardized mean difference $\mathrm{SMD}=+0.58$) and stimulated compression ($\mathrm{SMD}=-0.34$) balanced to $|\mathrm{SMD}|\le 0.010$ after overlap weighting on activation state. \textbf{C--D.} Lane-adjusted contrasts for stimulated \textit{MED12} CRISPRi, decomposed into associations at matched activation ($\beta_{\mathrm{OW}}$, navy; matched $P$ at right) and adjustment differences ($\mathrm{Total}-\beta_{\mathrm{OW}}$, orange) across 14 RNA features in $\log_2(\mathrm{CP10K}+1)$ (\textbf{C}) and 7 surface ADT features in natural-log CLR (\textbf{D}), contrasting activation-attenuated \textit{IL2RA} mRNA ($P_{\mathrm{OW}}=0.346$) with persistent negative contrasts across \textit{MICAL2}, \textit{CD27}, \textit{NCOA3}, \textit{SLA}, \textit{PTPN22}, and BTLA/CD272 ADT, as well as opposite-direction \textit{LAG3} mRNA ($\mathrm{Total}=+0.2424$, $\beta_{\mathrm{OW}}=+0.2617$).}
\label{fig:decomposition}
\end{figure}

Because \textit{MED12} depletion elevates activation markers at rest while blunting full effector maturation~\citep{arce2025circuits,zhu2026gwcd4i}, stimulated gene drops could simply reflect slower global activation rather than direct locus-level control. We tested this distinction at two scales: across genes in the Zhu screen, and across matched single cells in Perturb-CITE-seq. In the Zhu screen, we modeled each gene's perturbation shift ($\Delta\log_2\mathrm{FC}$) as a function of how strongly that gene normally responds to TCR stimulation in control cells. Normal TCR induction explained only $7.0\%$ of linear variation and $9.5\%$ of smooth nonlinear variation across all 9,854 expressed features (STAR Methods; Fig.~\ref{fig:decomposition}A; Supplemental Tables~S3 and S8). Moreover, 58 Dual-BH $+\to-$ genes---including \textit{RHOB}, \textit{SLA}, \textit{MICAL2}, \textit{MAP3K8}, and \textit{TGFBR2}---dropped far more sharply than expected from their normal activation kinetics (standardized deviation from the smooth curve $z_{\mathrm{resid},\Delta}<-2$), whereas canonical targets like \textit{IL2RA} tracked the induction curve more closely.

To test whether gene-level contrasts persist among equally activated single cells, we built a cell-level activation score from non-switching genes and compared perturbed and control Teff cells at the same score. Specifically, we trained classifiers on non-targeting control Teff cells across held-out odd and even sequencing lanes (STAR Methods; Fig.~\ref{fig:decomposition}B). Within each half of the data (odd versus even lanes), we selected the top 300 non-switching activation genes separately to prevent circularity (gene-list overlap Jaccard $0.835$; held-out $\mathrm{AUROC}=0.9959$ for RNA and $0.9996$ for ADT). As expected, \textit{MED12} knockdown shifted resting cells toward an activated profile (standardized mean difference $\mathrm{SMD}=+0.583$) while holding stimulated cells back from full activation ($\mathrm{SMD}=-0.343$). Reweighting single cells by overlap propensity scores~\citep{li2018overlap,kitagawa1955decomp}---which upweights perturbed and control cells occupying the same activation range---equalized both distributions closely (post-weighting $|\mathrm{SMD}| \le 0.010$; stimulated effective sample sizes $1{,}572.3$ perturbed and $4{,}227.5$ control cells; STAR Methods).

Comparing 14 RNA and 7 surface protein features as descriptive associations adjusted for post-perturbation activation state~\citep{schisterman2009overadjustment} separated two regulatory behaviors (Fig.~\ref{fig:decomposition}C,D; Supplemental Tables~S3 and S8). For \textit{IL2RA}, matching activation state shrank the stimulated mRNA drop by $78.0\%$ toward zero (from unweighted $\mathrm{Total}=-0.1212$ to overlap-weighted $\beta_{\mathrm{OW}}=-0.0267$ $\log_2(\mathrm{CP10K}+1)$, versus $43.4\%$ attenuation at rest; Fig.~\ref{fig:decomposition}C), showing that most of its stimulated transcriptional drop tracks global activation lag. By contrast, \textit{MICAL2} ($\beta_{\mathrm{OW}}=-0.3666$), \textit{NCOA3} ($-0.0941$), \textit{SLA} ($-0.0876$), and \textit{PTPN22} ($-0.0449$) kept strong negative contrasts among equally activated cells, as did steady-sign \textit{CD27} ($\beta_{\mathrm{OW}}=-0.1222$) and surface BTLA ($-0.0816$ natural-log $\Delta\mathrm{CLR}$). Unexpectedly, \textit{LAG3} mRNA rose after restimulation under partial \textit{MED12} CRISPRi ($\mathrm{Total}=+0.2424$, $\beta_{\mathrm{OW}}=+0.2617$), opposite to its stimulated suppression in Zhu Perturb-seq and complete Cas9 knockouts (Fig.~\ref{fig:decomposition}C,D), suggesting dose- or protocol-sensitive regulation under partial knockdown. Activation matching therefore separates \textit{IL2RA}, whose stimulated loss tracks global activation progression, from \textit{MICAL2}, \textit{NCOA3}, \textit{SLA}, \textit{PTPN22}, and surface BTLA, which retain locus-level contrasts among equally activated cells.

\subsection*{Structural Mediator scaffolding, concordant H3K27ac remodeling, and state-specific TF dependencies accompany coactivator switching}

\begin{figure}[htbp]
\centering
\includegraphics[width=\textwidth]{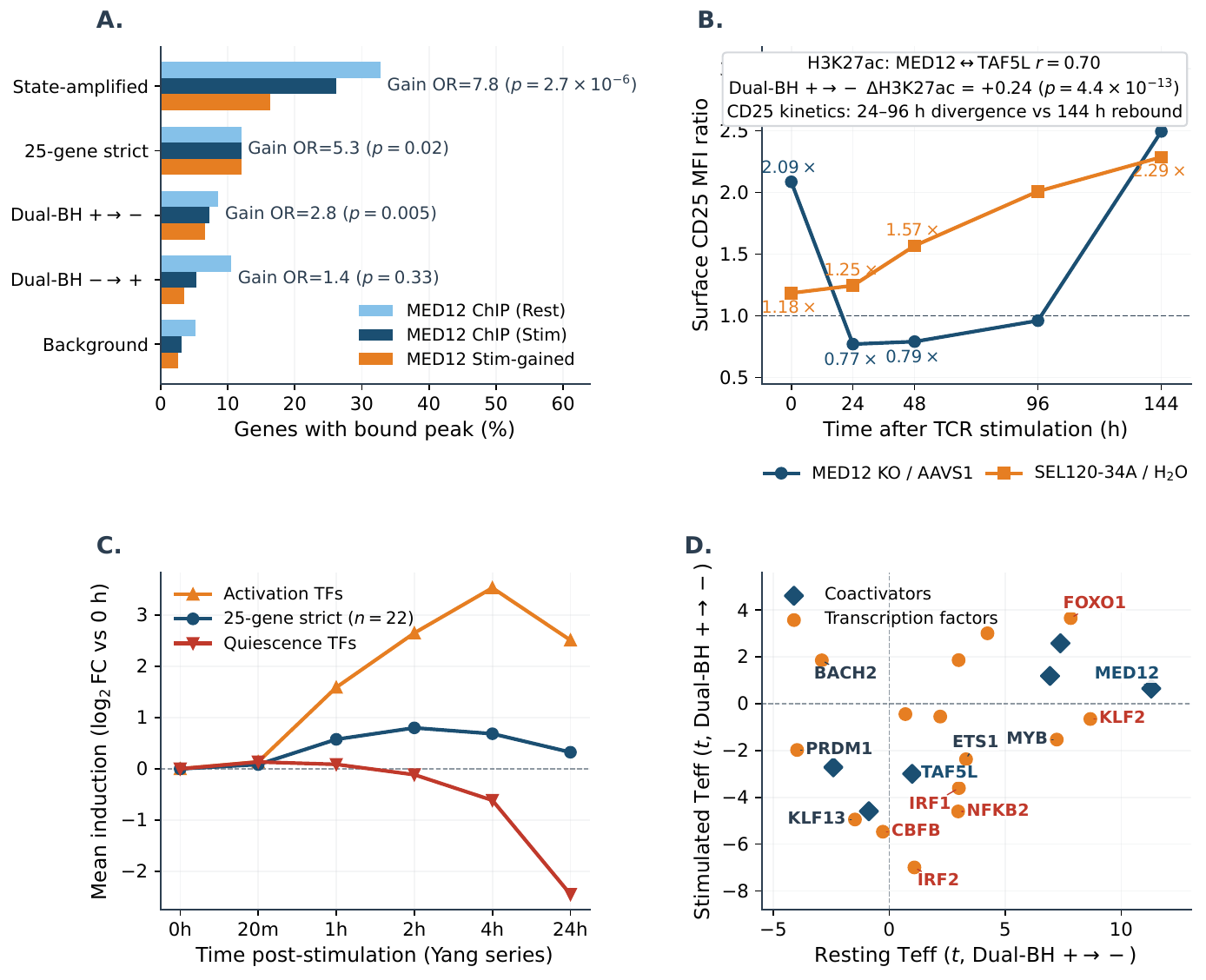}
\caption{\textbf{Structural Mediator scaffolding, concordant H3K27ac enhancer remodeling, and state-specific TF dependencies unite Mediator kinase and SAGA core.} \textbf{A.} Percentage of genes with resting, stimulated, and stimulation-gained \textit{MED12} ChIP-seq peaks across reversing and state-amplified gene classes compared against expressed background ($n=9{,}854$). \textbf{B.} Time course of surface CD25 MFI ratios in Teff comparing complete \textit{MED12} Cas9 deletion (\textit{MED12} KO / AAVS1, navy circles; early 24--96 h depression followed by 144 h rebound) versus dual-paralog catalytic CDK8/19 inhibition (SEL120-34A / $\mathrm{H}_2\mathrm{O}$, orange squares), annotated with Arce CUT\&RUN normalized H3K27ac enhancer concordance ($r=0.702$) between \textit{MED12} and \textit{TAF5L} knockouts. \textbf{C.} Primary human $\text{CD4}^+$ T cell activation kinetics (Yang time course, 0--24 h) showing rapid induction of four mapped activation TFs (\textit{IRF4}, \textit{MYC}, \textit{NFKB2}, \textit{STAT5A}), mean rise of 22 mapped 25-gene strict targets by 2 h, and silencing of six quiescence TFs (\textit{KLF2}, \textit{FOXO1}, \textit{ETS1}, \textit{TCF7}, \textit{LEF1}, \textit{BACH2}). \textbf{D.} State-specific TF perturbation rankings across Perturb-CITE-seq Teff (21 displayed of 28 tested perturbations; one-sample $t$-statistics across Dual-BH $+\to-$ loci), separating resting quiescence derepressors (\textit{KLF2}, \textit{FOXO1}, \textit{MYB}) from stimulated coactivation drivers (\textit{IRF2}, \textit{CBFB}, \textit{NFKB2}, \textit{KLF13}, \textit{IRF1}).}
\label{fig:mechanism}
\end{figure}

Because Mediator kinase and SAGA/ATAC subunits reverse the same genes, we asked whether the two complexes physically bind one another or instead act independently on shared enhancers, RNA polymerase II pausing, and state-specific transcription factors (Fig.~\ref{fig:mechanism}A--D; Supplemental Tables~S4 and S9). In Arce primary T cell \textit{MED12} affinity purification mass spectrometry (IP-MS), zero SAGA subunits copurified with \textit{MED12}~\citep{arce2025circuits}, ruling out a stable physical Mediator--SAGA super-complex. Turning to chromatin occupancy in Arce \textit{MED12} ChIP-seq~\citep{arce2025circuits}, Dual-BH $+\to-$ genes were enriched relative to expressed background for resting, stimulated, and stimulation-gained \textit{MED12} binding (stimulation-gained odds ratio [OR] $=2.80$, rising to $5.29$ for the 25-gene strict panel; Fig.~\ref{fig:mechanism}A). Moreover, over $71\%$ of resting Dual-BH $+\to-$ and 25-gene strict promoters were already marked by \textit{CXXC1}, the DNA-binding subunit of the H3K4 methyltransferase COMPASS complex, indicating that switching loci sit on pre-poised chromatin before TCR engagement.

Rather than binding physically, Mediator kinase and SAGA core converged on the same active enhancers. Across 22,730 H3K27ac CUT\&RUN peak regions in the Arce chromatin atlas (covering $87\%$ [132 of 151] of Dual-BH $+\to-$ genes), stimulated enhancer changes correlated tightly between \textit{MED12} and SAGA core \textit{TAF5L} knockouts ($r=0.702$ genome-wide; $r=0.665$ at Dual-BH $+\to-$ peaks; Fig.~\ref{fig:mechanism}B). Notably, Dual-BH $+\to-$ enhancers retained slightly higher H3K27ac in both \textit{MED12} ($+0.243$ stimulated $\log_2\mathrm{FC}$ vs.\ AAVS1) and \textit{TAF5L} ($+0.138$) knockouts than expressed background even as stimulated transcription fell (Supplemental Fig.~S4A), indicating that loss of transcription occurs downstream of enhancer acetylation. We next tested whether promoter-proximal RNAPII pausing explained locus specificity across 8,175 genes in RNAPII ChIP-seq ($95\%$ [144 of 151] of Dual-BH $+\to-$ covered). Deleting \textit{MED12} raised the RNAPII pausing index (promoter-to-body occupancy ratio) broadly across the entire genome after stimulation ($+0.178$ $\Delta\log_{10}\mathrm{PI}$ vs.\ AAVS1), and switching loci matched this genome-wide background shift ($+0.184$ in the 25-gene strict panel; $+0.165$ in Dual-BH $+\to-$; Supplemental Fig.~S4B; Supplemental Table~S9) rather than showing locus-selective pausing.

To test whether structural Mediator scaffolding or catalytic CDK8/19 kinase activity drives the switch~\citep{pelish2015mediator}, we compared complete \textit{MED12} deletion against the dual CDK8/19 inhibitor SEL120-34A in the Arce assays~\citep{rzymski2017sel120,arce2025circuits}. Complete \textit{MED12} knockout depressed surface CD25 MFI relative to AAVS1 across 24--48 h (staying slightly below control through 96 h) before a late 144 h rebound ($2.49\times$). Conversely, catalytic inhibition with SEL120-34A boosted stimulated CD25 MFI relative to $\mathrm{H}_2\mathrm{O}$ vehicle across 24--96 h ($1.25\times$ to $2.01\times$) and altered threefold fewer H3K4me1/2/3 chromatin regions than \textit{MED12} deletion (Fig.~\ref{fig:mechanism}B; Supplemental Fig.~S4C; Supplemental Tables~S4 and S9), reinforcing a structural rather than catalytic mechanism.

We next asked which transcription factors hand off control of switching loci between rest and stimulation. Integrating the Yang activation time course~\citep{yang2020chromatin} with all 5,127 targeted regulators in the genome-scale Zhu screen and 28 TF/regulator perturbations in Arce Perturb-CITE-seq mapped a clear two-phase transcription factor handoff (Fig.~\ref{fig:mechanism}C,D; Supplemental Table~S9). In unperturbed T cells (Yang time course), activation TFs (\textit{IRF4}, \textit{MYC}, \textit{NFKB2}, \textit{STAT5A}) surged by 4 h ($+3.53$ $\log_2\mathrm{FC}$ vs.\ 0 h), and 22 mapped 25-gene strict targets rose by 2 h ($+0.80$). Over the same window, six quiescence TFs (\textit{KLF2}, \textit{FOXO1}, \textit{ETS1}, \textit{TCF7}, \textit{LEF1}, \textit{BACH2}) dropped sharply by 24 h ($-2.45$). Across all three perturbation datasets, intact \textit{MED12} sustained resting \textit{KLF2} and \textit{FOXO1} expression. Directly knocking down \textit{KLF2} ($t=+8.67$, one-sample $t$-statistic on gene-level $\log_2\mathrm{FC}$ across the 151 Dual-BH $+\to-$ loci) or \textit{FOXO1} ($t=+7.82$) in resting Perturb-CITE-seq Teff cells phenocopied \textit{MED12} derepression (Fig.~\ref{fig:mechanism}D). After 48 h activation, positive dependence across the same targets shifted to stimulated TFs led by \textit{IRF2} ($t=-7.00$), \textit{CBFB}, \textit{KLF13}, \textit{NFKB2}, and \textit{IRF1} in Perturb-CITE-seq, complemented by \textit{BATF} in the larger genome-scale Zhu library (Supplemental Table~S9). Together, these profiles indicate that Mediator kinase and SAGA core act through shared enhancers and a broad stimulated RNAPII pausing shift as T cells hand off control from resting quiescence factors (\textit{KLF2}, \textit{FOXO1}) to stimulated effector factors (\textit{IRF2}, \textit{CBFB}, \textit{BATF}).

\subsection*{Switching genes enrich in IL-2/STAT5 and autoimmune risk loci and uncouple cytokine polarization from apoptosis}

\begin{figure}[htbp]
\centering
\includegraphics[width=\textwidth]{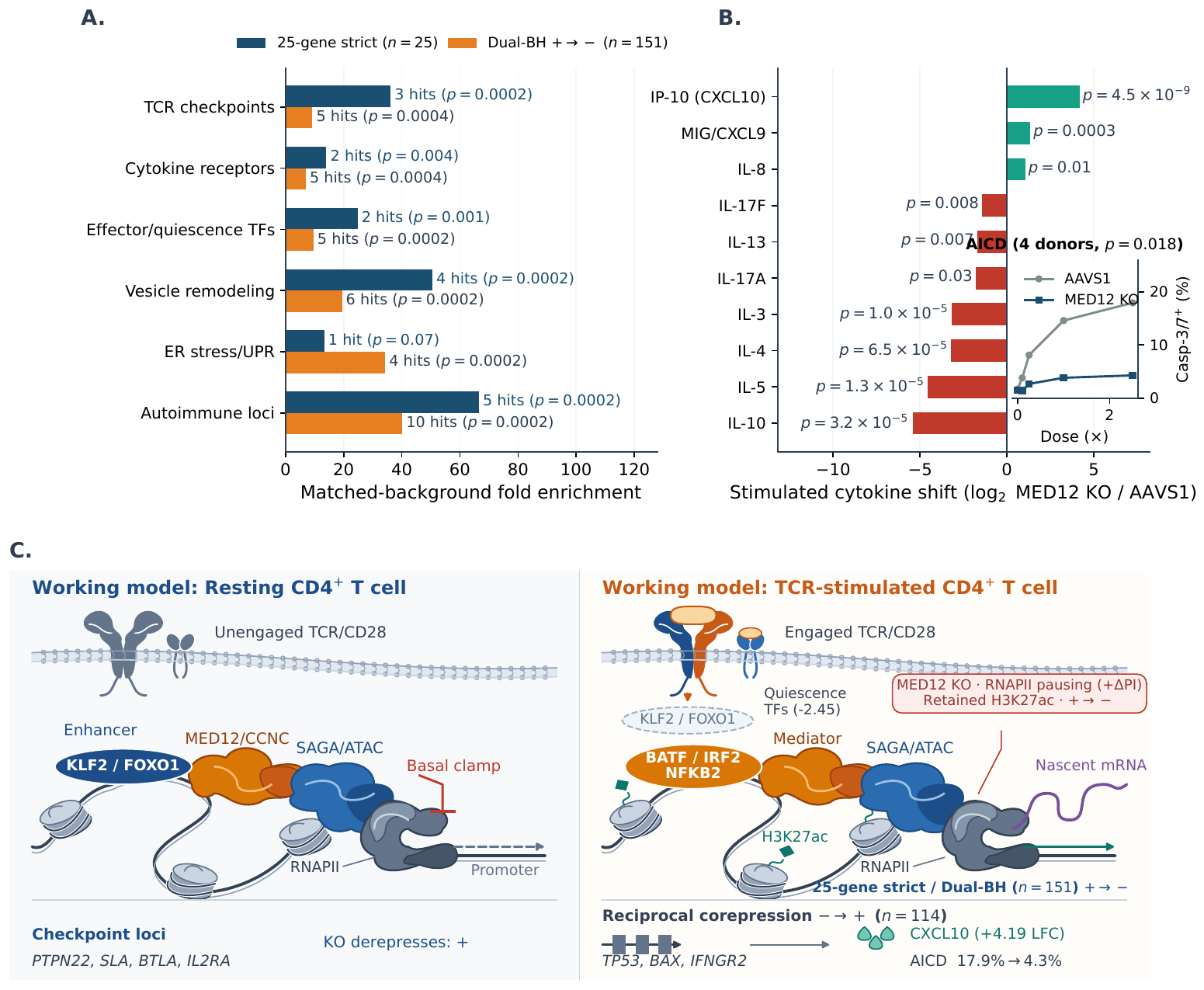}
\caption{\textbf{Switching loci concentrate in immune checkpoints and autoimmune risk genes and polarize downstream effector functions.} \textbf{A.} Expression- and induction-matched permutation enrichment ($B=5{,}000$) across five T cell pathways and a curated 16-gene autoimmune panel for the 25-gene strict panel ($n=25$, navy) and Dual-BH $+\to-$ ($n=151$, orange) genes (unbiased MSigDB Hallmark and GWAS Catalog enrichments in Supplemental Table~S10). \textbf{B.} Functional Arce Cas9 KO stimulated Teff Luminex secretome $\log_2$ fold shifts upon \textit{MED12} deletion relative to AAVS1 controls (four donors)~\citep{arce2025circuits}, showing collapse of Th2/regulatory/Th17 cytokines (IL-10, IL-5, IL-4, IL-3, IL-13, IL-17A, IL-17F) alongside elevated Th1-associated interferon chemokines (IP-10/CXCL10, MIG/CXCL9), paired with dose-dependent resistance to anti-CD3/CD28/CD2 activation-induced cell death (inset; 4 donors, donor-paired $P=0.018$). \textbf{C.} Working model summarizing resting quiescence restraint, state-specific TF dependencies, structural Mediator/SAGA chromatin concordance alongside broad RNAPII pausing, and bidirectional immune outputs.}
\label{fig:circuits}
\end{figure}

Finally, we asked which immune pathways and human disease genes depend on coactivator polarity switching, and how disrupting \textit{MED12} alters T cell cytokine secretion and survival in published four-donor effector assays~\citep{arce2025circuits} (Fig.~\ref{fig:circuits}A,B; Supplemental Table~S10). To prevent baseline expression or activation strength from inflating pathway overlap, we compared switching genes against background gene sets matched on both resting expression and TCR induction. Switching loci enriched strongly in MSigDB Hallmark IL-2/STAT5 Signaling ($5.57\times$ in the 25-gene strict panel, $3.73\times$ in the 72 concordant targets, and $2.39\times$ in Dual-BH $+\to-$; Supplemental Table~S10). They likewise enriched in autoimmune risk genes pooled across seven traits in the GWAS Catalog ($2.97\times$, $1.98\times$, and $1.97\times$). Across five curated T cell pathway modules, Dual-BH $+\to-$ genes likewise enriched in TCR feedback checkpoints, cytokine receptors, quiescence/effector TFs, vesicle trafficking, and endoplasmic reticulum (ER) stress proteostasis (Fig.~\ref{fig:circuits}A).

Testing a curated panel of 16 human autoimmune and immune-dysregulation genes~\citep{bottini2004ptpn22,lowe2007il2ra,dendrou2009il2ra,stanford2014ptpn22} reinforced this signal (Fig.~\ref{fig:circuits}A). Positive-to-negative switchers reached $66.5$-fold enrichment in the 25-gene strict panel ($31\%$ [5 of 16]) and $40.1$-fold in Dual-BH $+\to-$ ($63\%$ [10 of 16]: \textit{IL2RA}, \textit{IL2RB}, \textit{PTPN22}, \textit{SLA}, \textit{LAG3}, \textit{MAP3K8}, \textit{TGFBR2}, \textit{IKBKB}, \textit{CCR1}, and \textit{CD82}). By contrast, opposite $-\to+$ genes showed zero enrichment across all five T cell pathway modules and the 16-gene autoimmune panel ($0\%$ [0 of 6] enriched) and instead tracked interferon and apoptotic pathways. Downstream functional assays in stimulated \textit{MED12}-knockout Teff cells (four donors)~\citep{arce2025circuits} revealed a striking polarization of effector output. Th2 and regulatory cytokines collapsed relative to AAVS1 controls ($\log_2$ fold changes in $\mathrm{pg/mL}+1$), led by IL-10 ($-5.43$), IL-5 ($-4.56$), and IL-4 ($-3.22$). Th17 cytokines IL-17A ($-1.79$) and IL-17F ($-1.42$) also declined alongside a modest dip in IL-2 ($-0.72$). In the same secretome, Th1-associated interferon chemokines CXCL10 ($+4.19$) and CXCL9 ($+1.35$) surged, echoing stimulated \textit{IFNGR2} derepression in the Zhu screen (Fig.~\ref{fig:circuits}B; Supplemental Table~S10). Simultaneously, \textit{MED12} deletion cut activation-induced apoptosis fourfold at 72 h under top-dose restimulation, from $17.9\%$ in AAVS1 controls to $4.3\%$ in \textit{MED12}-knockout Teff cells (Fig.~\ref{fig:circuits}B inset, C; Supplemental Table~S10), even though coactivator knockdown raised \textit{TP53} and \textit{BAX} mRNA after stimulation in the Zhu screen. Coactivator polarity switching thus concentrates in IL-2/STAT5 and autoimmune risk loci while \textit{MED12} loss uncouples Th2/Th17 collapse and Th1 chemokine induction from effector T cell apoptosis.

\section*{Discussion}

Transcriptional coactivators are widely modeled as static positive amplifiers, yet our cross-cohort synthesis shows that structural Mediator kinase (\textit{MED12}--\textit{CCNC}) and SAGA core/HAT subunits (\textit{TADA1}, \textit{TAF6L}, \textit{SUPT20H}, \textit{SGF29}, and orthogonal \textit{TAF5L}) act as state-gated polarity switches across human $\text{CD4}^+$ T cell activation (Fig.~\ref{fig:circuits}C). In resting T cells, both assemblies restrain \textit{IL2RA}, negative TCR adaptors (\textit{PTPN22}, \textit{SLA}), and inhibitory receptors (\textit{LAG3}, BTLA), limiting tonic sensitivity before antigen encounter; after 48 h TCR stimulation, they invert polarity to support expression of the same loci. By contrast, costimulatory \textit{CD27} requires positive coactivation in both states, whereas paracrine \textit{IL2} stays silent at rest and drops upon \textit{MED12} deletion after stimulation. Restraining resting \textit{IL2RA} while supporting stimulated receptor induction---central axes of IL-2 homeostasis and immune tolerance~\citep{malek2008il2,boyman2012il2}---allows coactivator switching~\citep{arce2025circuits,zhu2026gwcd4i} to tune inhibitory feedback without silencing basal \textit{CD27} costimulation.

Methodologically, calibrating perturbation screens against matched sham controls, donor splits, and directional tests removes shared-control artifacts across all 9,853 expressed human genes~\citep{squair2021pseudobulk,hartman2026seed,zhu2025auprc,asiaee2026context}, while Perturb-CITE-seq extends polarity switching directly to five surface receptors (CD7, CD226, BTLA, $\mathrm{TCR}\alpha\beta$, and CD48). Matching single cells on cross-validated activation scores~\citep{kitagawa1955decomp,li2018overlap,schisterman2009overadjustment} separates overall activation delay from gene-level control: stimulated \textit{IL2RA} mRNA loss shrinks by $78.0\%$ among equally activated cells, whereas \textit{MICAL2}, \textit{NCOA3}, \textit{SLA}, \textit{PTPN22}, and surface BTLA retain strong negative contrasts (and \textit{LAG3} rises under partial CRISPRi). In \textit{FOXP3}$^+$ Treg cells, bulk \textit{MED12}-knockout collapse is buffered and \textit{TAF5L} collapse disappears, consistent with constitutive Treg CD25 expression~\citep{dendrou2009il2ra} and lineage enhancer circuitry~\citep{arce2025circuits,umhoefer2026foxp3}. Meanwhile, SAGA DUB subunits \textit{USP22} and \textit{ATXN7L3}---known to stabilize Treg \textit{FOXP3}~\citep{cortez2020foxp3}---show no Teff polarity switching, separating SAGA's DUB and core/HAT roles.

Biochemically, Mediator kinase and SAGA core/HAT converge without forming a physical complex in \textit{MED12} IP-MS. Paralog buffering explains weak single-knockdown effects for \textit{CDK8}, \textit{CDK19}, and \textit{MED13}~\citep{fant2019cdk8,luyties2022kinase}, leaving \textit{MED12} and \textit{CCNC} as the essential kinase-module subunits. Moreover, catalytic CDK8/19 inhibition with SEL120-34A~\citep{pelish2015mediator,rzymski2017sel120,arce2025circuits} boosts stimulated CD25 across 24--96 h and perturbs threefold fewer H3K4 regions than \textit{MED12} knockout. Paired with the monotonic Cas9 knockout gradient from \textit{MED12} through core Mediator (\textit{MED31}, \textit{MED30}, \textit{MED11}, \textit{MED14}) to distal Tail \textit{MED24}---mirroring yeast CKM cryo-EM anchoring~\citep{luyties2022kinase}---our findings point to structural Mediator scaffolding rather than kinase catalysis. Across chromatin, \textit{MED12} and \textit{TAF5L} knockouts share concordant stimulated H3K27ac changes alongside a genome-wide stimulated RNAPII pausing increase~\citep{arce2025circuits}. Intact coactivators sustain resting quiescence factors \textit{KLF2} and \textit{FOXO1}~\citep{kuo1997lklf,carlson2006klf2,kerdiles2009foxo1}, while \textit{BACH2} is silenced upon activation~\citep{roychoudhuri2013bach2}. After stimulation, transcriptional control shifts to \textit{IRF2}, \textit{CBFB}, \textit{KLF13}, \textit{NFKB2}, \textit{IRF1}, and \textit{BATF}~\citep{li2012batf_irf4} together with IL-2/STAT5 signaling~\citep{lin2012stat5}, consistent with a shared enhancer and TF relay~\citep{sabari2018condensation}.

Finally, unbiased enrichment across IL-2/STAT5 signaling and seven-trait autoimmune GWAS genes---reinforced by 10 curated autoimmune loci---links coactivator switching directly to human immune genetics~\citep{bottini2004ptpn22,lowe2007il2ra,stanford2014ptpn22}. Simultaneously, \textit{MED12} deletion uncouples Th2/Th17 collapse and CXCL9/CXCL10 induction from activation-induced apoptosis, yielding fourfold survival protection across four donors~\citep{arce2025circuits} that aligns with sustained antitumor persistence reported after \textit{MED12} ablation in human CAR T cells~\citep{freitas2022mediator}. Future experiments pairing acute degron depletion of \textit{MED12} and SAGA core subunits with enhancer base editing at persistent within-state targets such as \textit{PTPN22} and \textit{SLA}---alongside \textit{IL2RA}---during the first hours of TCR activation will directly separate immediate enhancer remodeling from downstream activation kinetics.

\subsection*{Limitations of the study}
Several limitations of this study warrant consideration. First, all analyses integrate three public primary human $\text{CD4}^+$ T cell studies (five GEO accessions) without generating new perturbation experiments. Second, donor counts remain modest across cohorts: four donors in the Zhu Perturb-seq screen (two within matched runs), three donors in Arce Cas9 RNA-seq (four donors in Luminex/AICD), and two pooled biological donors across eight lanes in Perturb-CITE-seq under partial CRISPRi. These sample sizes limit power for single-subunit contrasts such as \textit{TAF5L} and may contribute to differences in top stimulated TF hits between the 5,127-factor genome-scale screen and the 28-factor Perturb-CITE-seq library. In addition, Dual-BH intersects two marginal BH screens (complemented here by composite-null directional IUT), and module permutations evaluated the 25-gene strict panel derived in the discovery cohort. Third, single-cell overlap weighting conditions on post-perturbation activation scores ($S_{\mathrm{RNA}}$) with heteroskedasticity-consistent (HC0-type) sandwich standard errors, quantifying descriptive associations adjusted for post-perturbation activation~\citep{schisterman2009overadjustment} rather than unconfounded causal mediation from baseline, while bulk epigenomic assays lack single-cell weights. Fourth, autoimmune gene-set overlap does not localize causal noncoding variants inside specific enhancers, surface CD25 persistence was inferred from RNA--protein kinetics rather than pulse-chase turnover, and secretome/AICD assays examined \textit{MED12} knockout alone.

\section*{Resource availability}

\subsection*{Lead contact}
Further information and requests for resources and analytical code should be directed to and will be fulfilled by the lead contact, Amir Asiaee (\href{mailto:amir.asiaeetaheri@vumc.org}{amir.asiaeetaheri@vumc.org}).

\subsection*{Materials availability}
This computational study generated no new wet-laboratory reagents or biological specimens.

\subsection*{Data and code availability}
This study reanalyzes publicly available primary human $\text{CD4}^+$ T cell datasets and generated no new sequencing data. All previously published NCBI Gene Expression Omnibus accession numbers and original supplementary sources are listed in the Key resources table (\citealp{yang2020chromatin,arce2025circuits,zhu2026gwcd4i}). All analysis pipelines, figure-generation scripts, and deterministic verification suites were implemented in Python~3.10 (SciPy, statsmodels, scikit-learn) and R (edgeR). Derived summary tables (Supplemental Tables~S1--S5 in machine-readable format, the full 9,853-human-gene discovery summary table, and Supplemental Tables~S6--S10 in the Supplemental Material) and code are provided as Supplemental Material and at \url{https://github.com/AsiaeeLab/tcell-context-regulation}, and will be archived with a persistent Zenodo DOI upon publication.

\section*{Acknowledgments}
The author thanks Alexander Marson, Ronghui Zhu, Maya Arce, Jing Yang, Stephen Eyre, Austin Hartman, and colleagues for making primary human T cell Perturb-seq, Perturb-CITE-seq, CUT\&RUN, ChIP-seq, kinetic RNA-seq, secretome, and off-target annotation resources publicly available. No external funding was received for this work.

\section*{Author contributions}
A.A.\ conceived the study, designed the methodology, performed all formal analyses, wrote the software and manuscript, generated all figures, and verified all numerical results.

\section*{Declaration of interests}
The author declares no competing interests.

\section*{Declaration of generative AI and AI-assisted technologies in the manuscript preparation process}
During the preparation of this work, the author used Gemini (Google) and Codex (OpenAI) in order to write and audit analysis code, check numerical consistency between results and text, and edit the manuscript for language and readability. After using these tools, the author reviewed and edited the content as needed and takes full responsibility for the content of the published article.

\section*{STAR Methods}

\subsection*{Key resources table}

\begin{table}[htbp]
\centering
\caption*{\textbf{Key resources and public primary human $\text{CD4}^+$ T cell datasets integrated in this study.} Raw count matrices, sequencing metadata, and supplementary tables were retrieved directly from NCBI GEO and published journal archives across three source studies (Zhu 2026, Arce 2025, and Yang 2020).}
\footnotesize
\setlength{\tabcolsep}{4.5pt}
\begin{tabular}{@{}p{4.6cm}p{3.8cm}p{6.9cm}@{}}
\toprule
Reagent or resource & Source / Identifier & Analytical Scope in Present Study \\
\midrule
Zhu CRISPRi Perturb-seq & GSE314342~\citep{zhu2026gwcd4i} & 12,256 target/control pseudobulks (4 donors; Rest, 8 h, 48 h) \\
Arce arrayed Cas9 KO RNA-seq & GSE276096~\citep{arce2025circuits} & Teff and Treg Mediator KOs across 3 donors (48 h restim) \\
Arce multimodal Perturb-CITE-seq & GSE278572~\citep{arce2025circuits} & 133,149 QC singlets (2 pooled donors, 8 lanes, 48 h restim), 65 guides, 130 non-isotype ADTs (+7 isotypes) \\
Arce H3K27ac CUT\&RUN atlas & GSE244035~\citep{arce2025circuits} & 22,730 peak-matrix regions (\textit{MED12}, \textit{TAF5L}, \textit{USP22}, etc.) \\
Yang primary $\text{CD4}^+$ T cell kinetics & GSE138767~\citep{yang2020chromatin} & Nuclear RNA-seq time series (0, 20 m, 1 h, 2 h, 4 h, 24 h) \\
IP-MS, ChIP, SEL120, Luminex & Arce Supp.\ Data~\citep{arce2025circuits} & \textit{MED12} partners, RNAPII pausing (PI), H3K4, CD25 MFI, 4-donor cytokines/AICD \\
Promoter 10-mer off-target seeds & \citet{hartman2026seed} & 3$^\prime$ 10-mer spacer seed matches at TSS $\pm 1\,$kb (plus $\pm 2\,$kb flags) \\
\bottomrule
\end{tabular}
\end{table}

\subsection*{Experimental model and study participant details}
All reanalyzed datasets profiled de-identified primary human $\text{CD4}^+$ T cells isolated from healthy adult blood donors across three public source studies spanning five NCBI GEO accessions~\citep{yang2020chromatin,arce2025circuits,zhu2026gwcd4i} (full donor, assay, lane, and guide provenance in Supplemental Table~S5). From the Zhu genome-scale CRISPRi Perturb-seq resource (GSE314342; 278,684 upstream pseudobulks)~\citep{zhu2026gwcd4i}, we extracted a subset of 12,256 target and control pseudobulks spanning resting, 8 h stimulated, and 48 h stimulated cells from four donors (two matched within identical experimental runs). At 48 h, \textit{MED12} comprises 186 post-QC cells across two guides (22 cells for guide 1 and 164 cells for guide 2), compared with 191 pre-filter cells in upstream guide summaries where the lower-count guide falls below Zhu's minimum cell threshold for per-guide differential expression. Arrayed Cas9 ribonucleoprotein knockout RNA-seq (GSE276096, part of parent series GSE271090)~\citep{arce2025circuits} profiled sorted conventional Teff and \textit{FOXP3}$^+$ Treg cells across three donors under resting and 48 h restimulated conditions across \textit{MED12}, \textit{MED31}, \textit{MED30}, \textit{MED11}, \textit{MED14}, \textit{MED24}, and AAVS1 control guides. Multimodal Zim3-dCas9 Perturb-CITE-seq (GSE278572)~\citep{arce2025circuits} profiled 133,149 singlets passing quality control from two biological donors pooled across eight lanes and four hashtag oligonucleotide cell-state conditions (resting Teff, resting Treg, 48 h restimulated Teff, and 48 h restimulated Treg). The panel captured 65 guides and 137 surface antibodies (130 non-isotype ADTs plus 7 isotype controls). Epigenomic and functional resources comprised H3K27ac CUT\&RUN (GSE244035, 22,730 peak-matrix regions)~\citep{arce2025circuits} and primary human $\text{CD4}^+$ T cell stimulation RNA-seq kinetics (GSE138767: 0, 20 min, 1 h, 2 h, 4 h, and 24 h)~\citep{yang2020chromatin}. We also integrated \textit{MED12} IP-MS, \textit{MED12}/\textit{CXXC1} ChIP-seq, H3K4me1/2/3 CUT\&RUN, and four-donor Luminex secretome tables (Arce Supplemental Data~3), four-donor AICD apoptosis assays (Arce Supplemental Data~8), RNAPII pausing and SEL120-34A CD25 flow cytometry tables (Arce Supplemental Data~16)~\citep{arce2025circuits}, and GENCODE promoter 10-mer off-target seed annotations~\citep{hartman2026seed}.

\subsection*{Method details}

\paragraph{Target-agnostic subunit screen, joint empirical null, directional IUT, and split-donor validation.}
Published Zhu Perturb-seq pseudobulks ($n=12{,}256$) were normalized to $\log_2(\mathrm{CPM}+1)$~\citep{squair2021pseudobulk,zhu2026gwcd4i}. We screened all 36 Mediator and SAGA candidates across intrinsic quality control criteria: presence in resting, 8 h, and 48 h arms, $\ge 2$ sgRNAs per arm, on-target expression, and zero neighbor, distal, or low-expression library flags (20 passing). We then applied an \textit{IL2RA}-independent activity gate ($\ge 100$ downstream DEGs and inter-guide correlation $>0.10$ where both guides were evaluable; 10 passing). Those 10 subunits defined the six-subunit reversing core (\textit{MED12}, \textit{CCNC}, \textit{TADA1}, \textit{TAF6L}, \textit{SUPT20H}, and SAGA/ATAC HAT subunit \textit{SGF29}), four active non-reversing controls (\textit{MED15}, \textit{MED23}, \textit{USP22}, \textit{ATXN7L3}), and the seven-subunit panel adding \textit{CDK8}.

To calibrate multi-condition contrasts without shared-baseline inflation, we drew $B=10{,}000$ non-targeting shams within each condition and donor simultaneously across all panel subunits, preserving exact subgroup sizes and sharing the resting draw across 8 h and 48 h contrasts. We retained expressed features ($\ge 5$ Non-Targeting CPM in at least one arm): $n=9{,}853$ human genes plus \textit{PuroR} (9,854 total) at 48 h, and $n=9{,}724$ human genes plus \textit{PuroR} (9,725 total) at 8 h. \textit{PuroR} is excluded from all strict and Dual-BH human gene sets. For each feature, we computed donor-matched (averaging within-donor effects across all four donors) and pooled signed mean effects $\mathrm{sgnE}_{\mathrm{Rest}}$ and $\mathrm{sgnE}_{\mathrm{Stim}}$ from $\log_2[(\overline{\mathrm{CPM}}_{\mathrm{pert}}+1)/(\overline{\mathrm{CPM}}_{\mathrm{NT}}+1)]$, plus context shifts $\Delta = \mathrm{sgnE}_{\mathrm{Stim}} - \mathrm{sgnE}_{\mathrm{Rest}}$. From sham-standardized $z_{\mathrm{Rest}}$, $z_{\mathrm{Stim}}$, and $z_{\Delta}$ (denoted $z_{\mathrm{R}}$ and $z_{\mathrm{S}}$ in Table~\ref{tab:census}), we called strict unanimous human gene counts ($6/6 \to 0/6$, $n=72$; $0/6 \to 6/6$, $n=42$; Supplemental Table~S1), calibrated counts ($z_{\mathrm{Rest}}>2, z_{\mathrm{Stim}}<-2$ and opposite-sign counterparts), and state-amplified deepening ($z_{\mathrm{Rest}}<-2, z_{\mathrm{Stim}}<-2, z_\Delta<-3$). We also computed Dual-BH screen intersections ($\max(\mathrm{FDR}_{\mathrm{Rest}}, \mathrm{FDR}_{\mathrm{Stim}}) < 0.05$ with opposite sham-standardized signs)~\citep{benjamini1995fdr} and exact composite-null directional intersection--union tests ($p_{\mathrm{IUT},g}=\max(p_{\mathrm{rest},g}^+, p_{\mathrm{stim},g}^-)$ for $+\to-$ and the symmetric counterpart for $-\to+$, BH-adjusted across the 9,853 human genes). Effect-size filters required minimum panel-mean shifts ($|\mathrm{sgnE}|\ge 0.05$, denoted $|\hat{\beta}_{\mathrm{panel}}|$) and per-subunit effects ($\min|\hat{\beta}|\ge 0.02$ $\log_2\mathrm{FC}$) in both rest and stimulation. To verify stability against in-sample subunit selection, we repeated context-shift estimation across all six balanced 2-versus-2 donor splits. We also screened guide spacers across the nine-target panel (six core subunits plus \textit{CDK8}, \textit{USP22}, and \textit{ATXN7L3}) and six-core subset on both strands for contiguous 3$^\prime$ 10-mer matches within $\pm 1\,$kb of representative GENCODE TSSs alongside $\pm 2\,$kb neighbor flags~\citep{hartman2026seed}.

\paragraph{Module specificity, Cas9 knockout models, Perturb-CITE-seq replication, and formal interaction tests.}
Across the Zhu screen, we evaluated 21 subunits in seven complexes by pairwise genome-wide $\Delta\log_2\mathrm{FC}$ Pearson correlations and $B=20{,}000$ two-sided permutations of $|\Delta|$ that shuffled resting and stimulated labels within each donor's pseudobulks. In the Arce Cas9 knockout cohort, donor-blocked quasi-likelihood generalized linear models in edgeR~\citep{robinson2010edger,chen2016edger} estimated resting effects, stimulated effects, and $\mathrm{KO}\times\mathrm{Stim}$ interactions. Set-level effects were tested against $B=5{,}000$ permutations matched on 50 nearest baseline-expression and induction neighbors across the 25-gene strict panel, the 72 stringently concordant targets, and Dual-BH $+\to-$ sets (Supplemental Table~S2). Direct between-module contrasts (\textit{MED12} versus \textit{MED24}, \textit{MED11}, and \textit{MED14}) and three-way lineage contrasts (Teff versus Treg) used paired $t$-tests on per-donor gene-set mean $\log_2\mathrm{FC}$ shifts across the three biological donors in Cas9 KO and on per-lane single-cell $\log_2(\mathrm{CP10K}+1)$ gene-set shifts across the eight technical lanes in Perturb-CITE-seq. In Perturb-CITE-seq, gene-set context shifts in Table~\ref{tab:replication} used lane-level pseudobulk $\log_2[(\mathrm{CPM}_{\mathrm{pert}}+1)/(\mathrm{CPM}_{\mathrm{NT}}+1)]$ ($\ge 5$ CPM) weighted by cell count and tested against $B=2{,}000$ matched-gene permutations. Single-cell RNA ($\log_2(\mathrm{CP10K}+1)$) and surface ADTs across 130 non-isotype antibodies passing quality filtering (out of 137 total) were estimated as lane contrasts weighted by harmonic cell counts across lanes 1--8 against Non-Targeting controls, using CITE-seq centered log-ratio~\citep{stoeckius2017citeseq} alongside an isotype-referenced $\log_2(\mathrm{ADT}+1)-\overline{\log_2(\mathrm{isotype}+1)}$ check motivated by isotype-control protein denoising~\citep{mule2022dsb}.

\paragraph{Strictly nested out-of-fold activation classifier and overlap weighting.}
We regressed genome-wide perturbation shifts in the Zhu and Arce Cas9 cohorts on physiological induction $I_g = \log_2[(\overline{\mathrm{CPM}}_{\mathrm{Stim},g}+1)/(\overline{\mathrm{CPM}}_{\mathrm{Rest},g}+1)]$ using ordinary least squares (OLS, including the 8 h seven-subunit induction attenuation model in Supplemental Table~S6) and 7-knot cubic B-splines. Spline-excess loci were defined at $z_{\mathrm{resid},\Delta} < -2$ ($n=58$ Dual-BH $+\to-$ loci). In Perturb-CITE-seq, we excluded the 25-gene strict panel, the 72 stringently concordant $+\!\to\!-$ targets, Dual-BH $+\!\to\!-$ and $-\!\to\!+$ sets, state-amplified negative loci, 36 pre-specified T cell marker genes, and perturbed targets before feature selection. Strictly inside each training fold (odd lanes predicting even lanes, and vice versa), we selected the top 300 differential activation genes distinguishing resting from 48 h restimulated non-targeting control Teff cells ($\ge 25$ CPM, $+5$ pseudocount; top-300 fold Jaccard $0.835$). We trained $L_2$-regularized logistic classifiers ($C=0.05$ RNA, $C=0.10$ ADT) inside each fold to obtain strictly out-of-fold activation scores for every cell (overall held-out RNA $\mathrm{AUROC}=0.9959$, ADT $\mathrm{AUROC}=0.9996$). Rescaled logit activation scores ($S_{\mathrm{RNA}}$, Non-Targeting resting mean $0$ and stimulated mean $1$) entered within-condition assignment models $e(x) = P(\mathrm{Pert}=1 \mid \mathrm{spline}_6(S_{\mathrm{RNA}}), \mathrm{lane})$ clipped to $[0.01,0.99]$ (zero clipped cells for \textit{MED12}). The resulting overlap weights ($w_1 = 1 - \hat{e}$, $w_0 = \hat{e}$)~\citep{li2018overlap} balanced $|\mathrm{SMD}| \le 0.010$ with effective sample sizes of $1{,}152.8$ perturbed / $3{,}633.3$ control cells at rest and $1{,}572.3$ / $4{,}227.5$ stimulated cells. Finally, we compared unweighted lane-indicator OLS contrasts ($\mathrm{Total}$) against overlap-weighted least squares (WLS) associations ($\beta_{\mathrm{OW}}$) and descriptive adjustment differences ($\mathrm{Total} - \beta_{\mathrm{OW}}$)~\citep{kitagawa1955decomp,schisterman2009overadjustment}, applying Benjamini--Hochberg adjustment~\citep{benjamini1995fdr} across 252 combinations of perturbation, condition, and feature.

\paragraph{Chromatin normalization, RNAPII pausing, TF transition scans, external gene-set enrichment, and effector assays.}
We normalized raw CUT\&RUN counts across 22,730 H3K27ac peak regions (22,710 mapped via peak annotations and nearest TSS $\le 100\,$kb and gene-averaged) by pseudocount ($+1$) median-of-ratios size factors before comparing $\log_2$ fold changes against all other expressed genes excluding the tested gene set. Alongside H3K27ac, we evaluated promoter-proximal RNAPII pausing index (PI) shifts across 8,175 aligned genes ($\Delta\log_{10}\mathrm{PI} = \log_{10}\mathrm{PI}_{\mathrm{MED12}} - \log_{10}\mathrm{PI}_{\mathrm{AAVS1}}$; two-sided Wilcoxon $P=0.77$ for the 25-gene strict panel and $P=0.39$ for Dual-BH $+\to-$ versus expressed background) and published H3K4me1/2/3 CUT\&RUN differential mark--region counts ($\mathrm{FDR}<0.05$). Kinetic trajectories in the Yang time course (0--24 h) averaged mapped activation TFs (\textit{IRF4}, \textit{MYC}, \textit{NFKB2}, \textit{STAT5A}), quiescence TFs (\textit{KLF2}, \textit{FOXO1}, \textit{ETS1}, \textit{TCF7}, \textit{LEF1}, \textit{BACH2}), and 22 mapped 25-gene strict targets as $\log_2$ fold changes vs.\ 0 h~\citep{yang2020chromatin}. Unbiased external pathway and disease enrichment tested MSigDB Hallmark 2020, Reactome 2022, and the GWAS Catalog 2023 seven-trait autoimmune union alongside the curated 16-gene autoimmune panel using $B=5{,}000$ expression- and induction-matched permutations and Fisher exact tests.

\subsection*{Quantification and statistical analysis}
Empirical $P$-values from the joint full-genome sham calibration ($B=10{,}000$), module label permutations ($B=20{,}000$), and matched-gene permutations ($B=5{,}000$ in Cas9 KO and pathway/GWAS enrichment; $B=2{,}000$ in Perturb-CITE-seq) equaled $(k+1)/(B+1)$. Multiple-hypothesis testing across Dual-BH screens, composite-null directional IUT, overlap-weighted contrasts (252 tests), and TF perturbation scans used Benjamini--Hochberg false discovery rate adjustment~\citep{benjamini1995fdr}. Overlap-weighted single-cell contrasts used conditional HC0-type sandwich Wald tests. H3K27ac peak and RNAPII pausing shifts used two-sided Wilcoxon tests, while TF scans tested 5,127 Zhu screen regulators (Welch $t$-tests vs.\ expressed background) and 28 Perturb-CITE-seq perturbations (one-sample $t$-tests across Dual-BH $+\to-$ genes with BH adjustment). Stimulated Teff Luminex cytokines ($\log_2[\mathrm{pg/mL}+1]$) and AICD apoptotic percentages across $n=8$ wells per group (two guides across four donors) used two-sided unpaired Welch $t$-tests alongside 3-df donor-paired $t$-tests ($P=0.018$ for 72 h top-dose AICD). Exact sample sizes and test statistics are reported in Tables~\ref{tab:census}--\ref{tab:replication}, Supplemental Tables~S1--S10, and figure legends.

\bibliographystyle{unsrtnat}
\bibliography{refs}

\end{document}


\maketitle

\section*{Supplementary Figures}

\begin{figure}[htbp]
\centering
\includegraphics[width=\textwidth]{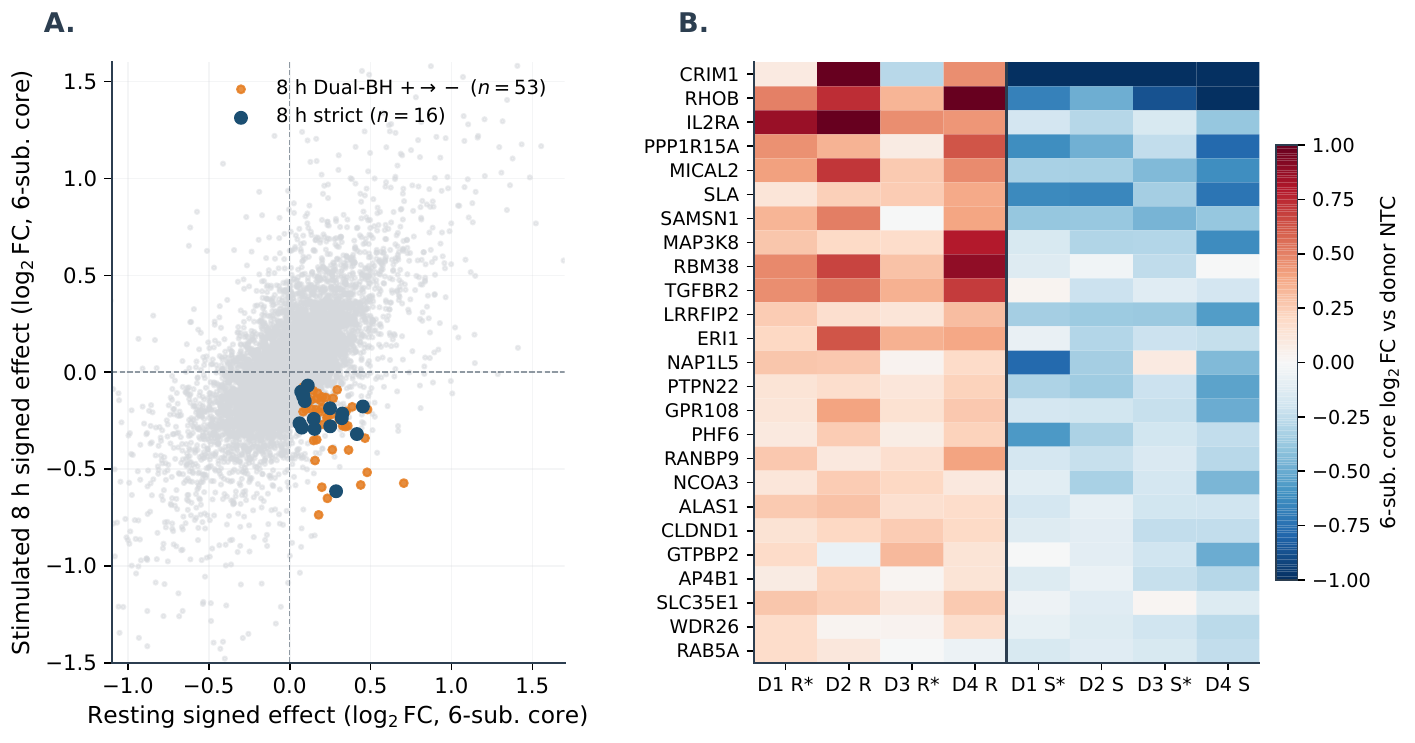}
\caption{\textbf{Early 8 h onset and donor-resolved consistency of strict coactivator sign reversal.} \textbf{A.} Resting versus 8 h stimulated signed mean effects ($\log_2\mathrm{FC}$) across the six-subunit reversing core ($n=9{,}724$ expressed human genes plus \textit{PuroR}, 9,725 total in the Zhu Perturb-seq screen, \texttt{GSE314342}), highlighting 16 unanimous strict $+\to-$ loci ($P_{\mathrm{emp}}=2.0\times 10^{-4}$) and 53 dual-marginal Benjamini--Hochberg (Dual-BH) $+\to-$ loci at $\mathrm{FDR}<0.05$ (with 72 Dual-BH $-\to+$ loci also detected in Table~S6). \textbf{B.} Donor-level perturbation $\log_2$ fold changes (color scale clipped to $[-1,+1]$) across resting (R) and 48 h stimulated (S) states for all 25 genes in the 25-gene strict panel across four donors (D1: \texttt{CE0006864}; D2: \texttt{CE0008162}; D3: \texttt{CE0008678}; D4: \texttt{CE0010866}), with asterisks marking the two matched-run donors (\texttt{CE0006864} and \texttt{CE0008678}) processed in identical 10x Chromium runs (24/25 reversing on two-donor mean, 96.0\%; 19/25 in both donors individually).}
\label{fig:S1}
\end{figure}

\begin{figure}[htbp]
\centering
\includegraphics[width=0.95\textwidth]{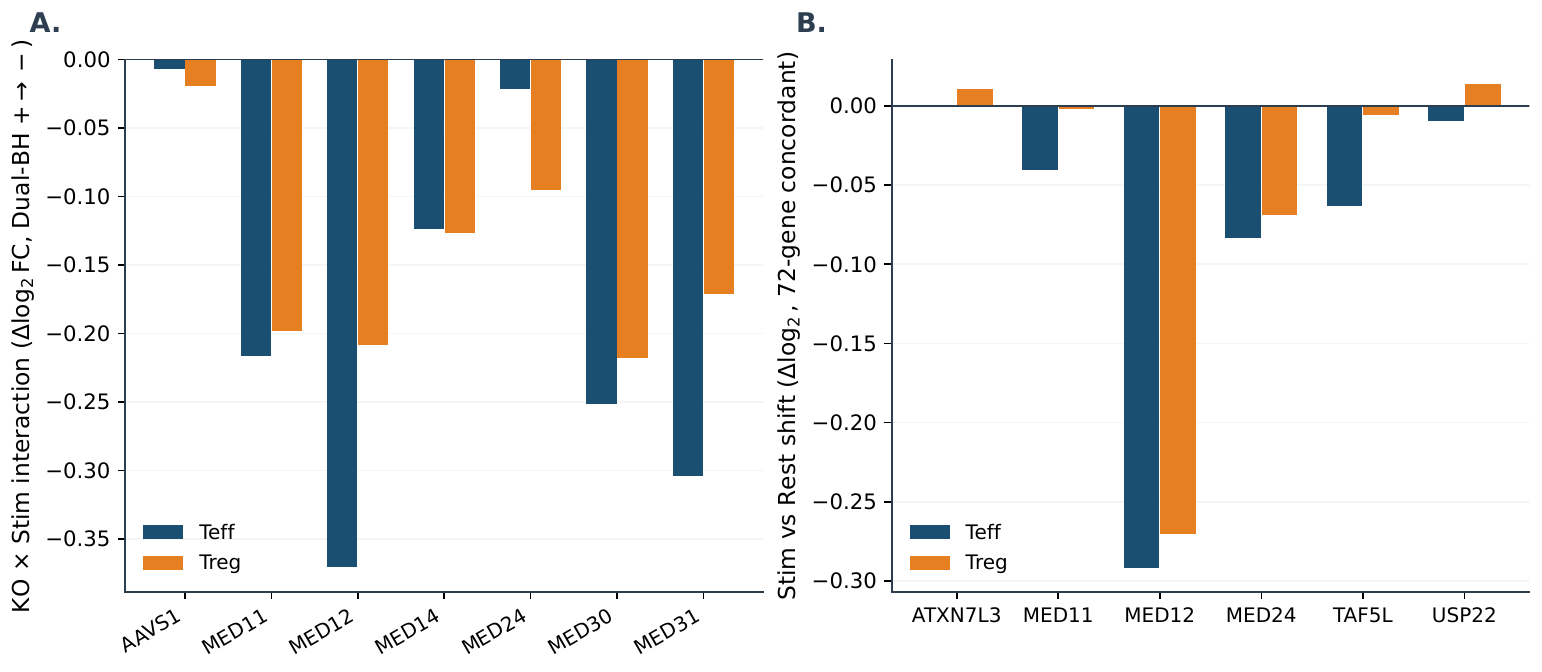}
\caption{\textbf{Lineage-specific dampening of stimulated collapse in regulatory T cells across external cohorts.} \textbf{A.} Comparison of $\mathrm{KO}\times\mathrm{Stimulation}$ interaction magnitudes ($\Delta\log_2\mathrm{FC}$) across expressed Dual-BH $+\!\to\!-$ loci in Arce Cas9 KO (\texttt{GSE276096}) conventional Teff (navy) versus \textit{FOXP3}$^+$ Treg (orange) cells across six Mediator knockouts and the AAVS1 control contrast. \textbf{B.} Comparison of lane-pseudobulk $\mathrm{Stim}-\mathrm{Rest}$ mean shifts ($\Delta\log_2$ ratio vs.\ Non-Targeting) across the 72 stringently concordant loci in Arce Perturb-CITE-seq (\texttt{GSE278572}) Teff versus Treg cells, showing preserved \textit{MED12} shift and lineage-specific attenuation of \textit{TAF5L} stimulated collapse in Treg.}
\label{fig:S2}
\end{figure}

\begin{figure}[htbp]
\centering
\includegraphics[width=\textwidth]{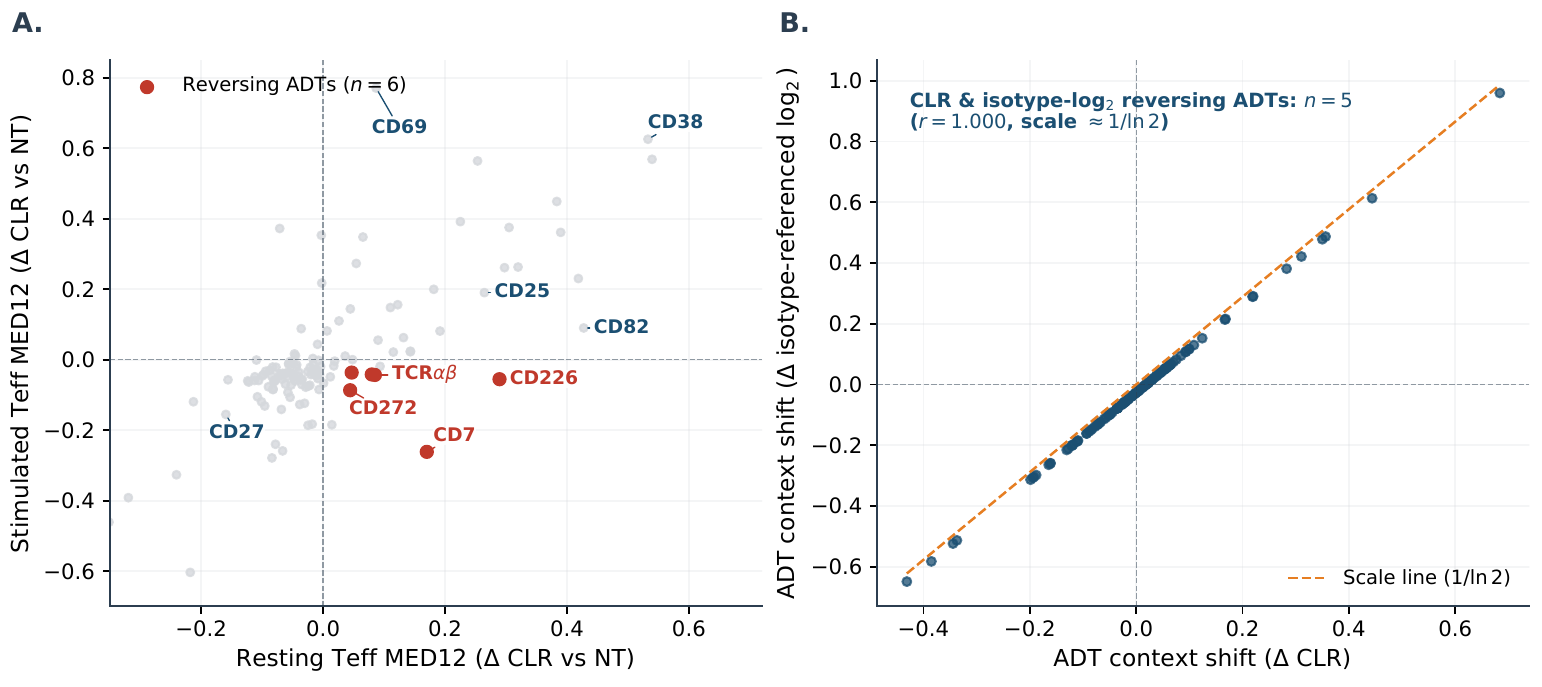}
\caption{\textbf{Surface proteome reprogramming and normalization scaling across 130 non-isotype antibodies passing quality filtering in Arce Perturb-CITE-seq (\texttt{GSE278572}).} \textbf{A.} Resting versus stimulated Teff \textit{MED12} CRISPRi surface changes ($\Delta\mathrm{CLR}$ vs.\ Non-Targeting) across all 130 non-isotype ADTs passing quality filtering (plus 7 isotype controls; 137 total panel antibodies), highlighting six CLR-reversing markers ($\mathrm{CLR}_{\mathrm{Rest}}>0.02$ and $\mathrm{CLR}_{\mathrm{Stim}}<-0.02$: CD7, CD226, BTLA/CD272, $\mathrm{TCR}\alpha\beta$, CD48, CD11a) alongside downward-shifting CD25. \textbf{B.} Relationship between CLR and isotype-referenced $\log_2$ scaling ($\log_2(\mathrm{ADT}+1)-\overline{\log_2(\mathrm{isotype}+1)}$; $r=1.000$, scale $\approx 1/\ln 2$), confirming five dual-metric reversing surface antibodies passing both criteria (CD7, CD226, BTLA/CD272, $\mathrm{TCR}\alpha\beta$, CD48).}
\label{fig:S3}
\end{figure}

\begin{figure}[htbp]
\centering
\includegraphics[width=\textwidth]{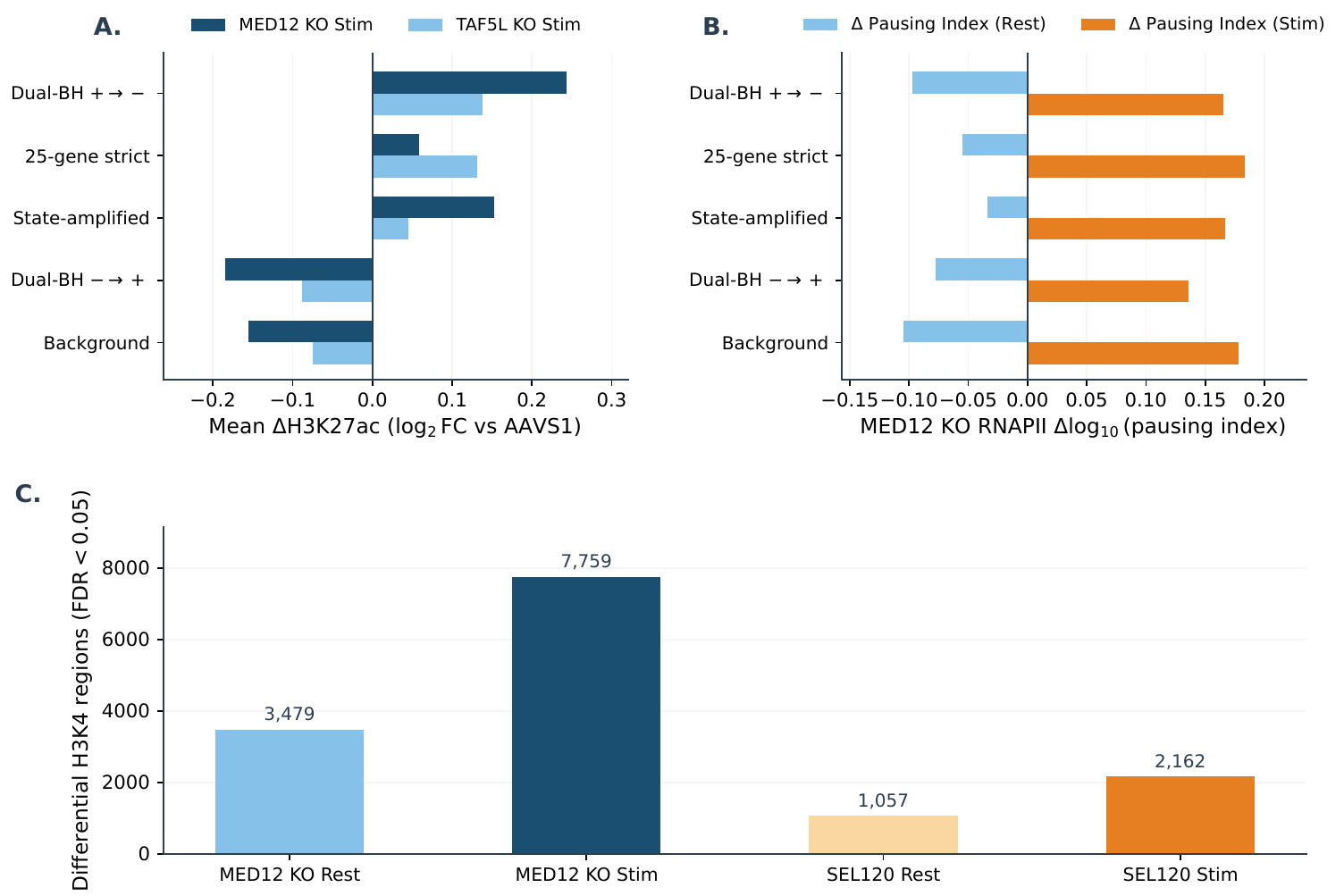}
\caption{\textbf{Enhancer H3K27ac retention, broad non-selective stimulated RNAPII promoter pausing, and H3K4 remodeling under structural versus catalytic Mediator disruption.} \textbf{A.} Mean pseudocount ($+1$) median-of-ratios-normalized $\Delta\mathrm{H3K27ac}$ ($\log_2\mathrm{FC}$ vs.\ AAVS1) across Arce H3K27ac CUT\&RUN (\texttt{GSE244035}) stimulated peak-matrix regions for \textit{MED12} and \textit{TAF5L} knockouts stratified by switching class. \textbf{B.} Mean \textit{MED12} KO change in promoter-proximal RNAPII pausing index ($\Delta\log_{10}\mathrm{PI}$) across resting and stimulated Teff (Arce Supplemental Data~16; $n=8{,}175$ aligned expressed genes), showing a broad genome-wide stimulated pausing increase ($+0.178$ background) matched by switching sets ($+0.165$ Dual-BH $+\!\to\!-$, $P=0.39$; $+0.184$ 25-gene strict panel, $P=0.77$). \textbf{C.} Genome-wide differential H3K4me1/2/3 CUT\&RUN peak counts ($\mathrm{FDR}<0.05$, Arce Supplemental Data~3) comparing structural \textit{MED12} deletion (3,479 Rest; 7,759 Stim) against catalytic CDK8/19 inhibition (SEL120-34A: 1,057 Rest; 2,162 Stim).}
\label{fig:S4}
\end{figure}

\clearpage
\section*{Supplementary Tables Guide}

All machine-readable supplementary datasets are provided as tab-separated files under \texttt{paper/tables/} alongside the full 9,853-human-gene discovery summary (\texttt{exp01\_discovery\_9853\_human\_summary.csv}). The schema summary below lists file paths, dimensions, and key variables for Supplementary Tables~S1--S5, followed by Supplemental Summary Tables~S6--S10 recording all gene-level, module-level, formal interaction, strictly out-of-fold overlap-weighted, epigenomic, and functional statistics.

\begin{table}[htbp]
\centering
\caption*{\textbf{Supplementary tables guide: overview and schema summary of Supplementary Tables S1--S5.} Each TSV file is generated deterministically from \texttt{code/v3/build\_supp\_tables.py} directly from \texttt{results/v3/} outputs.}
\footnotesize
\setlength{\tabcolsep}{4pt}
\begin{tabular}{@{}lp{5.8cm}lp{5.6cm}@{}}
\toprule
Table & File Name (\texttt{paper/tables/}) & Shape & Contents and Key Columns \\
\midrule
Table S1 & \texttt{Table\_\allowbreak S1\_\allowbreak Reversing\_\allowbreak Loci\_\allowbreak Master.tsv} & $304 \times 83$ & Master human-gene table containing the 302-gene union of the 25-gene strict panel ($n=25$), all 72 stringently concordant $+\!\to\!-$ targets ($n=72$), all 42 reciprocal $-\!\to\!+$ switchers ($n=42$), Dual-BH $+\!\to\!-$ ($n=151$), and Dual-BH $-\!\to\!+$ ($n=114$) loci plus reference loci \textit{CD27} and \textit{IL2} (\textit{PuroR} excluded); donor-matched/pooled signed effects, $z$-scores, BH FDRs, composite-null directional IUT FDRs, donor $\log_2\mathrm{FC}$, guide concordance, and promoter 10-mer seed flags. \\
Table S2 & \texttt{Table\_\allowbreak S2\_\allowbreak MultiCohort\_\allowbreak Replication.tsv} & $26 \times 30$ & Summary replication ledger across \texttt{GSE276096} (6 Mediator KOs plus AAVS1 contrast in Teff/Treg) and \texttt{GSE278572} (6 Perturb-CITE-seq perturbations in Teff/Treg), reporting side-by-side 25-gene strict, 72 concordant, and Dual-BH $+\!\to\!-$ resting/stimulated means, shifts ($\Delta$), flip fractions, and matched-gene $P$-values. \\
Table S3 & \texttt{Table\_\allowbreak S3\_\allowbreak State\_\allowbreak Decomposition.tsv} & $252 \times 21$ & Single-cell \texttt{GSE278572} strictly nested out-of-fold RNA activation-score SMD before and after overlap weighting, effective sample sizes ($\mathrm{ESS}_{\mathrm{pert}}$, $\mathrm{ESS}_{\mathrm{nt}}$), propensity clipping rates, lane-adjusted contrast ($\mathrm{Total}$), overlap-weighted within-state association ($\beta_{\mathrm{OW}}$), adjustment difference ($\mathrm{Total}-\beta_{\mathrm{OW}}$), retained ratio ($\beta_{\mathrm{OW}}/\mathrm{Total}$), conditional HC0-type sandwich SE, $P_{\mathrm{OW}}$, and 252-test BH $q$-values across 21 RNA/ADT features. \\
Table S4 & \texttt{Table\_\allowbreak S4\_\allowbreak Chromatin\_\allowbreak TF\_\allowbreak Relay.tsv} & $62 \times 39$ & Multi-modal \textit{MED12} ChIP-seq enrichment (Arce Supplemental Data~3), pseudocount ($+1$) median-of-ratios-normalized \texttt{GSE244035} H3K27ac mean shifts (\textit{MED12}, \textit{TAF5L}, \textit{BATF}), RNAPII pausing index shifts (Arce Supplemental Data~16), and \texttt{GSE278572} Perturb-CITE-seq TF perturbation statistics (of 28 tested perturbations) in \texttt{Resting\_Teff} and \texttt{Stimulated\_Teff}. \\
Table S5 & \texttt{Table\_\allowbreak S5\_\allowbreak Donor\_\allowbreak Assay\_\allowbreak Provenance.tsv} & $10{,}998 \times 12$ & Complete donor, assay, lane, and guide provenance registry separating the three public source studies (\texttt{Zhu\_2026}, \texttt{Arce\_2025}, \texttt{Yang\_2020}) across five GEO accessions, including 48 h \textit{MED12} post-QC cell-count reconciliation (186 cells across two guides vs.\ 191 upstream pre-filter cells). \\
\bottomrule
\end{tabular}
\end{table}

\clearpage
\setcounter{table}{5}

\begin{table}[htbp]
\centering
\caption{\textbf{Representative gene-level kinetics, four-donor intervals, directional IUT, and split-donor/off-target checks in the Zhu genome-scale $\text{CD4}^+$ Perturb-seq screen (GSE314342).} Signed donor-matched mean effects ($\mathrm{sgnE}$), 8 h intermediates, context $z_\Delta$ scores, four-donor ranges (\texttt{CE0006864}, \texttt{CE0008162}, \texttt{CE0008678}, \texttt{CE0010866}), and non-targeting control expression (CPM) are shown alongside strict-tier verification counts.}
\label{tab:s6_kinetics}
\scriptsize
\setlength{\tabcolsep}{3.2pt}
\begin{tabular}{@{}llrrrrrrp{3.1cm}@{}}
\toprule
\textbf{Gene} & \textbf{Class} & \textbf{Rest} & \textbf{8 h} & \textbf{48 h} & \textbf{$z_\Delta$} & \textbf{4-Donor Rest} & \textbf{4-Donor 48 h} & \textbf{Notes} \\
\midrule
\textit{IL2RA} & 72 conc.\ ($+\to-$) & $+0.740$ & $-0.001$ & $-0.254$ & $-9.37$ & $[+0.445, +1.186]$ & $[-0.384, -0.158]$ & 8 h attenuation through zero \\
\textit{LAG3} & Dual-BH ($+\to-$) & $+1.287$ & $-0.010$ & $-0.446$ & $-8.30$ & $[+1.102, +1.460]$ & $[-0.609, -0.132]$ & 8 h attenuation through zero \\
\textit{PTPN22} & 72 conc.\ ($+\to-$) & $+0.166$ & $+0.249$ & $-0.352$ & $-8.92$ & $[+0.123, +0.227]$ & $[-0.533, -0.217]$ & 8 h positive before 48 h flip \\
\textit{SLA} & 72 conc.\ ($+\to-$) & $+0.249$ & $-0.186$ & $-0.589$ & $-9.67$ & $[+0.127, +0.378]$ & $[-0.728, -0.338]$ & Early strict 8 h flipper \\
\textit{CCR7} & 42 switch ($-\to+$) & $-0.950$ & $-1.039$ & $+1.331$ & $+7.58$ & $[-1.313, -0.251]$ & $[+1.214, +1.425]$ & Bidirectional homing switch \\
\textit{IFNGR2} & 42 switch ($-\to+$) & $-0.754$ & $-0.270$ & $+1.278$ & $+7.04$ & --- & --- & Interferon receptor derepression \\
\textit{PSME1} & 42 switch ($-\to+$) & $-0.139$ & $+0.099$ & $+0.298$ & $+12.19$ & $[-0.275, -0.000]$ & $[+0.134, +0.380]$ & Immunoproteasome subunit \\
\textit{TP53} & 42 switch ($-\to+$) & $-0.172$ & $+0.032$ & $+0.139$ & $+6.01$ & $[-0.293, -0.122]$ & $[-0.039, +0.388]$ & Pro-apoptotic regulator \\
\textit{BAX} & 42 switch ($-\to+$) & $-0.243$ & $-0.116$ & $+0.274$ & $+9.50$ & $[-0.407, -0.093]$ & $[+0.102, +0.388]$ & Pro-apoptotic effector \\
\textit{CD27} & State-amp.\ ($-\to-$) & $-0.550$ & $-1.634$ & $-1.587$ & $-7.42$ & $[-0.701, -0.418]$ & $[-2.120, -0.897]$ & Unidirectional coactivation \\
\textit{IL2} & Stimulated-arm & $-0.322$ & $-0.928$ & $-1.610$ & $-0.61$ & \multicolumn{2}{c}{$z_{\mathrm{Rest}}=+0.95$, $z_{\mathrm{Stim}}=-0.20$} & Ctrl $8.1$ (Rest), $843.8$ CPM (8 h) \\
\bottomrule
\end{tabular}
\vspace{4pt}
{\footnotesize\raggedright
Notes: Values under Rest, 8 h, and 48 h report signed donor-matched mean effects ($\mathrm{sgnE}$). Across 9,853 expressed human genes (\textit{PuroR} excluded from all strict and Dual-BH sets), the six-subunit core captured 72 strict $+\to-$, 42 strict $-\to+$, 151 Dual-BH $+\to-$, and 114 Dual-BH $-\to+$ human loci (173 calibrated $-\to+$ human genes, 42.4-fold excess over sham; 25 of 42 met calibrated $z$-scores and 24 met Dual-BH; 73 pooled strict $+\to-$). Under exact composite-null directional IUT ($\mathrm{FDR}<0.05$), 60 human genes passed $+\to-$ (34 overlapping strict 72) and 24 passed $-\to+$ (13 overlapping strict 42); at $|\hat{\beta}_{\mathrm{panel}}|\ge 0.05$, 72/72 and 40/42 passed (53/72 and 26/42 at per-subunit $\min|\hat{\beta}|\ge 0.02$). Across all six balanced 2-vs-2 donor splits, discovery-vs-held-out $\Delta$ Pearson $r=0.633\text{--}0.705$, recovering 26--58 strict $+\to-$ and 11--85 strict $-\to+$ loci in held-out donors. At 8 h, Dual-BH identified 53 $+\to-$ and 72 $-\to+$ loci (4 of 16 strict 8 h $+\to-$ loci also met the 48 h strict rule), while 8 h physiological induction explained $R^2=0.022$ of pooled seven-subunit absolute attenuation. Across the 72 stringently concordant targets / 25-gene strict panel, concordance of panel means across independent guide positions held in 70/72 and 25/25, $\ge 3/4$ donors in 71/72 and 24/25 (18/25 in all 4/4 donors), matched-run two-donor means in 68/72 and 24/25 (59/72 and 19/25 in both donors individually), and zero 10-mer promoter seed matches within $\pm 1\,$kb of representative TSSs across 9-target guides in 66/72 and 21/25 (68/72 and 22/25 across the six core guides alone).\par}
\end{table}

\begin{table}[htbp]
\centering
\caption{\textbf{Module specificity permutations, arrayed Cas9 knockout replication (\texttt{GSE276096}), Perturb-CITE-seq surface/transcriptomic effects (\texttt{GSE278572}), and direct between-module and lineage interaction tests.} Panel A lists all ten within-donor condition-label module permutations ($B=20{,}000$); Panel B summarizes \texttt{GSE276096} 25-gene strict and candidate interactions; Panel C lists \texttt{GSE278572} surface ADTs and \textit{TAF5L}/\textit{IL2} checks; Panel D reports direct paired between-module and Teff-vs-Treg interaction tests.}
\label{tab:s7_modules_rep}
\scriptsize
\setlength{\tabcolsep}{3.5pt}

\par\noindent\textbf{A. Module Permutations across Zhu Perturb-seq Complexes (\texttt{GSE314342}; $B=20{,}000$)}\par\smallskip
\begin{tabular}{@{}lrr@{\qquad}lrr@{}}
\toprule
\textbf{Module} & \textbf{$\Delta_{\mathrm{25}}$} & \textbf{$P_{\mathrm{perm}}$} & \textbf{Module} & \textbf{$\Delta_{\mathrm{25}}$} & \textbf{$P_{\mathrm{perm}}$} \\
\midrule
Mediator Kinase Active & $-0.697$ & $1.0\times 10^{-4}$ & TFIID Active & $-0.188$ & $0.481$ \\
SAGA Core Active & $-0.627$ & $5.0\times 10^{-5}$ & BAF Active & $-0.247$ & $0.261$ \\
Mediator Kinase Buffered & $-0.144$ & $0.453$ & Integrator Active & $-0.114$ & $0.664$ \\
Mediator Tail Core & $-0.034$ & $0.882$ & PAF1C Active & $-0.038$ & $0.903$ \\
SAGA DUB Active & $-0.079$ & $0.752$ & CCR4-NOT Active & $+0.036$ & $0.933$ \\
\bottomrule
\end{tabular}
\par\vspace{2pt}{\raggedright Pairwise $\Delta$ correlation: $r=0.454$ within the six-subunit core, $0.206$ vs.\ SAGA DUB, $0.112$ vs.\ Mediator Tail, $0.098$ vs.\ TFIID/BAF/PAF1C.\par}

\medskip
\par\noindent\textbf{B. Arrayed Cas9 Knockout 25-Gene Strict Interactions and Candidates (\texttt{GSE276096} Teff)}\par\smallskip
{\setlength{\tabcolsep}{2.2pt}%
\begin{tabular}{@{}lrrrrl@{}}
\toprule
\textbf{KO / Locus} & \textbf{Rest LFC} & \textbf{Stim LFC} & \textbf{Int.\ ($\mathrm{KO}\!\times\!\mathrm{S}$)} & \textbf{Test} & \textbf{$P$-value} \\
\midrule
\textit{MED12} (25 / 72 set) & $+0.212$ / $+0.323$ & $-0.259$ / $-0.095$ & $-0.471$ / $-0.418$ & Matched & $0.0048$ / $2.0\times 10^{-4}$ \\
\textit{MED31} / \textit{MED30} (25) & --- / --- & --- / --- & $-0.330$ / $-0.279$ & Matched & $0.029$ / $0.167$ \\
\textit{MED11} / \textit{MED14} (25) & --- / --- & --- / --- & $-0.230$ / $-0.147$ & Matched & $0.191$ / $0.181$ \\
\textit{MED24} / AAVS1 (25) & --- / --- & --- / --- & $+0.037$ / $-0.013$ & Matched & $0.801$ / $0.471$ \\
\textit{IL2RA} / \textit{PTPN22} & $+0.333$ / $+0.180$ & $-0.170$ / $-0.193$ & $-0.503$ / $-0.374$ & $\mathrm{KO}\!\times\!\mathrm{S}$ & $0.0078$ / $0.016$ \\
\textit{MAP3K8} / \textit{MICAL2} & $+0.930$ / $+0.355$ & $-0.035$ / $-1.044$ & $-0.965$ / $-1.399$ & $\mathrm{KO}\!\times\!\mathrm{S}$ & $0.0014$ / $7.1\times 10^{-7}$ \\
\textit{NCOA3} / \textit{LAG3} & $+0.237$ / $+1.393$ & $-0.472$ / $-0.065$ & $-0.708$ / $-1.458$ & $\mathrm{KO}\!\times\!\mathrm{S}$ & $3.9\times 10^{-9}$ / $2.6\times 10^{-4}$ \\
\textit{SLA} / \textit{IL2} & $-0.021$ / $+0.062$ & $-0.586$ / $-1.169$ & $-0.565$ / --- & Int./Stim & $4.8\times 10^{-4}$ / $1.7\times 10^{-4}$ \\
\bottomrule
\end{tabular}}

\medskip
\par\noindent\textbf{C. Perturb-CITE-seq Surface ADTs (\textit{MED12} CRISPRi) and \textit{TAF5L} / \textit{IL2} RNA Checks (\texttt{GSE278572})}\par\smallskip
{\setlength{\tabcolsep}{2.2pt}%
\begin{tabular}{@{}lrrlp{3.7cm}@{}}
\toprule
\textbf{Feature / Set} & \textbf{Rest} & \textbf{Stim} & \textbf{Shift / Scale} & \textbf{Notes / $P$-value} \\
\midrule
CD25 (Hu.CD25 ADT) & $+0.264$ & $+0.190$ & $\Delta\mathrm{CLR}$ & Partial attenuation \\
CD7 / CD226 (ADT) & $+0.170$ / $+0.289$ & $-0.261$ / $-0.055$ & $\Delta\mathrm{CLR}$ & Dual-metric surface flips \\
BTLA (CD272) / $\mathrm{TCR}\alpha\beta$ / CD48 & $+0.044$/$+0.085$/$+0.080$ & $-0.087$/$-0.043$/$-0.042$ & $\Delta\mathrm{CLR}$ & Dual-metric surface flips \\
CD11a / CD27 (ADT) & $+0.047$ / $-0.160$ & $-0.037$ / $-0.155$ & $\Delta\mathrm{CLR}$ & CLR flip / unidirectional \\
\textit{IL2} mRNA (\textit{MED12}) & $+0.0076$ & $-0.0335$ & $\log_2\mathrm{CP10K}$ & Rest $P=0.30$; Stim $P=0.0024$ \\
\textit{TAF5L} 25 / 72 (Teff) & $+0.015$ / $+0.031$ & $-0.043$ / $-0.032$ & $\Delta=-0.058$/$-0.063$ & Shift $P=0.0290$/$5.0\times 10^{-4}$; flip $P=0.434$/$0.0325$ \\
\textit{TAF5L} Dual-BH / \textit{IL2RA} & --- & --- & $\Delta=-0.035$ & $P=0.0015$; \textit{IL2RA} $P=0.403$, $0.306$ \\
\textit{TAF5L} Treg; DUBs (72) & --- & --- & $\Delta=-0.006$/$+0.040$ & Treg $P=0.375$; DUBs $P=0.308$/$0.614$ \\
\bottomrule
\end{tabular}}

\medskip
\par\noindent\textbf{D. Direct Paired Between-Module and Three-Way Lineage (\texttt{Teff} vs.\ \texttt{Treg}) Interaction Tests}\par\smallskip
{\setlength{\tabcolsep}{2.4pt}%
\begin{tabular}{@{}llllrr@{}}
\toprule
\textbf{Cohort} & \textbf{Comparison} & \textbf{Set} & \textbf{$\Delta_A$ vs.\ $\Delta_B$} & \textbf{$\Delta\Delta$} & \textbf{Paired $P$} \\
\midrule
Cas9 ($n=3$ d.) & \textit{MED12} vs.\ \textit{MED24} & 25 / 72 & $-0.457$ vs.\ $+0.027$ & $-0.484$ / $-0.332$ & $0.0126$ / $0.0039$ \\
Cas9 ($n=3$ d.) & \textit{MED12} vs.\ \textit{MED11}/\textit{14} & 25-gene & $-0.457$ vs.\ $-0.247$/$-0.158$ & $-0.211$ / $-0.299$ & $0.0417$ / $0.0193$ \\
Cas9 ($n=3$ d.) & \textit{MED12} Teff vs.\ Treg & 72 / 25 & $-0.407$ vs.\ $-0.118$ & $-0.289$ / $-0.254$ & $9.1\times 10^{-4}$ / $0.0631$ \\
CITE ($n=8$ l.) & \textit{MED12} vs.\ \textit{MED24} & 25 / 72 & $-0.110$ vs.\ $-0.008$ & $-0.102$ / $-0.087$ & $4.0\times 10^{-5}$ / $1.6\times 10^{-5}$ \\
CITE ($n=8$ l.) & \textit{MED12} Teff vs.\ Treg & 25 / 72 & $-0.110$ vs.\ $-0.070$ & $-0.040$ / $-0.016$ & $0.0231$ / $0.1076$ \\
\bottomrule
\end{tabular}}
\end{table}

\clearpage

\begin{table}[htbp]
\centering
\caption{\textbf{Trajectory compression and overlap weighting on nested out-of-fold RNA activation scores in Arce Perturb-CITE-seq (GSE278572).} Top 300 control activation genes were selected strictly inside each training fold (odd$\to$even and even$\to$odd; fold Jaccard $0.835$), yielding overall held-out AUROC of $0.9959$ (RNA) and $0.9996$ (ADT). \textit{MED12} perturbation shifted $S_{\mathrm{RNA}}$ $\mathrm{SMD}=+0.583$ (Resting, balanced to $+0.010$; $\mathrm{ESS}=1{,}152.8$ pert / $3{,}633.3$ ctrl) and $-0.343$ (Stimulated, balanced to $+0.003$; $\mathrm{ESS}=1{,}572.3$ pert / $4{,}227.5$ ctrl; zero propensity clipping).}
\label{tab:s8_ow}
\scriptsize
\setlength{\tabcolsep}{2.6pt}
\begin{tabular}{@{}lllrrrrrp{3.6cm}@{}}
\toprule
\textbf{Cond.} & \textbf{Layer} & \textbf{Feature} & \textbf{Total} & \textbf{$\mathrm{Total}-\beta_{\mathrm{OW}}$} & \textbf{$\beta_{\mathrm{OW}}$} & \textbf{Retained} & \textbf{$P_{\mathrm{OW}}$} & \textbf{Notes / 252-Test BH $q$} \\
\midrule
Stim.\ Teff & RNA & \textit{IL2RA} & $-0.1212$ & $-0.0945$ ($78.0\%$) & $-0.0267$ & $22.0\%$ & $0.346$ & $\mathrm{SE}=0.0283$; $q=0.589$ \\
Rest.\ Teff & RNA & \textit{IL2RA} & $+0.2054$ & $+0.0891$ ($43.4\%$) & $+0.1164$ & $56.6\%$ & $4.8\times 10^{-4}$ & Residual within-state ($q=0.0023$) \\
Stim.\ Teff & RNA & \textit{MICAL2} & $-0.4031$ & $-0.0365$ & $-0.3666$ & $90.9\%$ & $8.8\times 10^{-103}$ & Persistent within-state ($q=3.7\times 10^{-101}$) \\
Stim.\ Teff & RNA & \textit{NCOA3} & $-0.1213$ & $-0.0273$ & $-0.0941$ & $77.5\%$ & $9.1\times 10^{-7}$ & Persistent within-state ($q=5.9\times 10^{-6}$) \\
Stim.\ Teff & RNA & \textit{SLA} & $-0.0725$ & $+0.0151$ & $-0.0876$ & $120.8\%$ & $1.2\times 10^{-9}$ & Persistent within-state ($q=1.1\times 10^{-8}$) \\
Stim.\ Teff & RNA & \textit{PTPN22} & $-0.0571$ & $-0.0122$ & $-0.0449$ & $78.6\%$ & $0.0091$ & Persistent within-state ($q=0.0313$) \\
Stim.\ Teff & RNA & \textit{CD27} & $-0.1222$ & $-0.0001$ & $-0.1222$ & $100.0\%$ & $8.5\times 10^{-28}$ & State-amplified reference ($q=1.8\times 10^{-26}$) \\
Stim.\ Teff & RNA & \textit{LAG3} & $+0.2424$ & $-0.0192$ & $+0.2617$ & $107.9\%$ & $7.8\times 10^{-24}$ & Opposite-direction CRISPRi ($q=1.3\times 10^{-22}$) \\
Stim.\ Teff & ADT & BTLA (CD272) & $-0.0867$ & $-0.0051$ & $-0.0816$ & $94.1\%$ & $1.4\times 10^{-16}$ & Surface checkpoint ($q=2.1\times 10^{-15}$) \\
Stim.\ Teff & ADT & CD122 (CD122) & $-0.0488$ & $-0.0027$ & $-0.0461$ & $94.4\%$ & $0.0018$ & IL-2 receptor $\beta$ chain ($q=0.0075$) \\
Stim.\ Teff & ADT & CD27 (CD27) & $-0.1553$ & $+0.0065$ & $-0.1617$ & $104.2\%$ & $2.8\times 10^{-28}$ & Surface costimulatory ref.\ ($q=6.5\times 10^{-27}$) \\
\bottomrule
\end{tabular}
\vspace{4pt}
{\footnotesize\raggedright
Induction curve variance explained across \texttt{GSE314342} six-subunit shifts: linear $R^2=0.070$ ($\Delta\log_2\mathrm{FC}$), 7-knot cubic B-spline $R^2=0.095$; single-arm linear Rest $1.1\%$ / Stim $2.4\%$; single-arm spline Rest $6.4\%$ / Stim $7.6\%$; spline-excess ($z_{\mathrm{resid},\Delta}<-2$): 12 of 25 genes in the 25-gene strict panel and 58 of 151 Dual-BH $+\to-$ loci.\par}
\end{table}

\begin{table}[htbp]
\centering
\caption{\textbf{Chromatin occupancy, H3K27ac enhancer remodeling, broad RNAPII promoter pausing, primary activation kinetics, and state-specific TF perturbations.} Panel A summarizes \textit{MED12} ChIP-seq stimulation-gained binding, \texttt{GSE244035} H3K27ac CUT\&RUN (covering 132/151 Dual-BH $+\to-$ genes), RNAPII pausing (144/151 Dual-BH $+\to-$ across 8,175 aligned genes), and \texttt{GSE138767} kinetics; Panel B lists \texttt{GSE278572} TF perturbation statistics across Dual-BH $+\to-$ targets.}
\label{tab:s9_chromatin_tf}
\footnotesize
\setlength{\tabcolsep}{4.5pt}

\par\noindent\textbf{A. Chromatin, H3K27ac, Pausing, \& Kinetics}\par\smallskip
{\scriptsize\setlength{\tabcolsep}{3.5pt}%
\begin{tabular}{@{}lp{5.8cm}r@{}}
\toprule
\textbf{Modality / Assay} & \textbf{Metric / Stratum} & \textbf{Value ($P$)} \\
\midrule
\textit{MED12} IP-MS (Arce Supp.\ Data~3) & SAGA subunits detected & $0$ rows ($\mathrm{BFDR}<0.05$) \\
\textit{MED12} ChIP-seq Stim-gained & 25-gene strict / Dual-BH $+\to-$ / State-amp & $\mathrm{OR}=5.29$ / $2.80$ / $7.80$ \\
H3K27ac Stim peak corr.\ & \textit{MED12} vs.\ \textit{TAF5L} (all / Dual-BH $+\to-$) & $r=0.702$ / $0.665$ \\
H3K27ac Stim peak corr.\ & \textit{MED12} vs.\ \textit{MED11} (all / Dual-BH $+\to-$) & $r=0.739$ / $0.803$ \\
Dual-BH $+\to-$ H3K27ac (132/151) & \textit{MED12} Rest / Stim; \textit{TAF5L} Stim & $+0.304$ / $+0.243$; $+0.138$ \\
RNAPII pausing ($\Delta\log_{10}\mathrm{PI}$, 144/151) & Background / Dual-BH $+\to-$ ($P=0.39$) / 25-gene ($P=0.77$) & $+0.178$ / $+0.165$ / $+0.184$ \\
H3K4me1/2/3 peaks ($\mathrm{FDR}<0.05$) & \textit{MED12} KO vs.\ SEL120-34A (Rest; Stim) & $3{,}479$; $7{,}759$ vs.\ $1{,}057$; $2{,}162$ \\
\texttt{GSE138767} primary kinetics & 4 Act.\ TFs (4 h) / 25-gene strict (2 h) / 6 Quies.\ TFs (24 h) & $+3.53$ / $+0.80$ / $-2.45$ \\
\bottomrule
\end{tabular}}

\medskip
\par\noindent\textbf{B. GSE278572 TF Perturbation Dependencies (Dual-BH $+\to-$)}\par\smallskip
\begin{tabular}{@{}lrr@{}}
\toprule
\textbf{Condition / TF} & \textbf{$t$-statistic} & \textbf{BH FDR} \\
\midrule
Resting Teff: \textit{MED12} & $+11.29$ & $3.1\times 10^{-20}$ \\
Resting Teff: \textit{KLF2} & $+8.67$ & $1.1\times 10^{-13}$ \\
Resting Teff: \textit{FOXO1} & $+7.82$ & $8.9\times 10^{-12}$ \\
Resting Teff: \textit{MYB} & $+7.22$ & $1.5\times 10^{-10}$ \\
Stimulated Teff: \textit{IRF2} & $-7.00$ & $2.4\times 10^{-9}$ \\
Stimulated Teff: \textit{CBFB} & $-5.47$ & $2.6\times 10^{-6}$ \\
Stimulated Teff: \textit{KLF13} & $-4.95$ & $1.9\times 10^{-5}$ \\
Stimulated Teff: \textit{NFKB2} / \textit{IRF1} & $-4.60$ / $-3.61$ & $5.1\times 10^{-5}$ / $0.0013$ \\
\bottomrule
\end{tabular}
\end{table}

\begin{table}[htbp]
\centering
\caption{\textbf{Unbiased external MSigDB/GWAS and curated pathway enrichments, stimulated Luminex secretome polarization, and activation-induced cell death (AICD) resistance upon \textit{MED12} Cas9 deletion (\texttt{GSE276096}).} Panel A reports expression- and induction-matched permutation fold enrichments ($B=5{,}000$) across unbiased external databases (MSigDB Hallmark 2020, GWAS Catalog 2023) and T cell modules; Panel B reports four-donor Luminex and 72 h $2.5\times$ anti-CD3/CD28/CD2 AICD contrasts across $n=8$ wells per group alongside 3-df donor-paired $P_{\mathrm{donor}}$.}
\label{tab:s10_pathways_func}
\scriptsize
\setlength{\tabcolsep}{4.0pt}

\par\noindent\textbf{A. Matched-Background External (MSigDB/GWAS) and Pathway Enrichments ($B=5{,}000$ permutations)}\par\smallskip
{\setlength{\tabcolsep}{3.0pt}%
\begin{tabular}{@{}lrrrr@{}}
\toprule
\textbf{Database / Module} & \textbf{Dual-BH Fold} & \textbf{Dual-BH $P$} & \textbf{25 / 72 Fold} & \textbf{25 / 72 $P$} \\
\midrule
MSigDB IL-2/STAT5 Signaling & $2.39\times$ (12) & $0.0040$ & $5.57\times$(4) / $3.73\times$(8) & $0.0042$ / $0.0012$ \\
MSigDB Allograft Rejection & $3.05\times$ (11) & $0.0012$ & $1.97\times$(1) / $2.41\times$(4) & $0.410$ / $0.077$ \\
GWAS Autoimmune Union (7 traits) & $1.97\times$ (18) & $0.0052$ & $2.97\times$(4) / $1.98\times$(9) & $0.0442$ / $0.0338$ \\
TCR Feedback \& Checkpoints & $9.2\times$ & $8.0\times 10^{-4}$ & $36.1\times$ & $2.0\times 10^{-4}$ \\
Cytokine \& Checkpoint Receptors & $6.9\times$ & $4.0\times 10^{-4}$ & $14.0\times$ & $0.0044$ \\
Effector \& Quiescence TFs & $9.6\times$ & $4.0\times 10^{-4}$ & $24.8\times$ & $0.0014$ \\
Vesicle Trafficking \& Surface & $19.4\times$ & $2.0\times 10^{-4}$ & $50.5\times$ & $2.0\times 10^{-4}$ \\
ER Stress \& UPR Proteostasis & $34.2\times$ & $2.0\times 10^{-4}$ & $13.3\times$ & $0.073$ \\
Curated Autoimmune Panel (16 genes) & $40.1\times$ ($10/16$) & $2.0\times 10^{-4}$ & $66.5\times$ ($5/16$) & $2.0\times 10^{-4}$ \\
Dual-BH $-\to+$ across 6 modules & $0/6$ hits & $1.0$ & --- & --- \\
\bottomrule
\end{tabular}}

\medskip
\par\noindent\textbf{B. Stimulated Teff Luminex Secretome \& 72 h AICD (\textit{MED12} Cas9 KO vs.\ AAVS1; four donors)}\par\smallskip
{\setlength{\tabcolsep}{4pt}%
\begin{tabular}{@{}lrrrl@{}}
\toprule
\textbf{Assay / Cytokine} & \textbf{$\log_2\mathrm{FC}$ / Mean} & \textbf{Welch $P$} & \textbf{Donor $P_{\mathrm{donor}}$} & \textbf{Direction} \\
\midrule
IL-10 & $-5.43$ & $3.2\times 10^{-5}$ & $0.0017$ & Collapse \\
IL-5 & $-4.56$ & $1.3\times 10^{-5}$ & $3.2\times 10^{-4}$ & Collapse \\
IL-4 & $-3.22$ & $6.5\times 10^{-5}$ & $0.0037$ & Collapse \\
IL-3 & $-3.19$ & $1.0\times 10^{-5}$ & $0.0035$ & Collapse \\
IL-17A / IL-13 & $-1.79$ / $-1.71$ & $0.030$ / $0.0069$ & $0.055$ / $8.2\times 10^{-4}$ & Collapse \\
IL-17F & $-1.42$ & $0.0075$ & $0.028$ & Collapse \\
IL-2 (secreted) & $-0.72$ & $0.086$ & $0.072$ & Modest trend \\
IP-10 (CXCL10) & $+4.19$ & $4.5\times 10^{-9}$ & $9.7\times 10^{-5}$ & Surge \\
MIG (CXCL9) / IL-8 & $+1.35$ / $+1.06$ & $2.8\times 10^{-4}$ / $0.011$ & $0.044$ / $0.20$ & Surge \\
AICD (72 h, $2.5\times$ anti-CD3/28/2) & $17.9\%$ vs.\ $4.3\%$ & $3.2\times 10^{-4}$ & $0.018$ & $4$-fold resistance \\
\bottomrule
\end{tabular}}
\end{table}